\documentclass[twocolumn]{aastex701}
\usepackage{amsmath}
\usepackage{soul}

\begin{document}

\title{Correcting for Detector Biases: A Unified View of the GRB Population from Swift-BAT and Fermi-GBM}

\author{Qijiao Fang}
\affiliation{The Key Laboratory of Cosmic Rays (Xizang University), Ministry of Education, Lhasa 850000, People’s Republic of China}
\email{fangqj2003@163.com}

\author{Yuhua Yao}
\altaffiliation{Correspondence: \href{mailto:yyao255@wisc.edu}{yyao255@wisc.edu}}
\affiliation{Wisconsin IceCube Particle Astrophysics Center, University of Wisconsin—Madison, Madison, WI 53706, USA}
\email{yyao255@wisc.edu}

\author{Yiqing Guo}
\affiliation{Key Laboratory of Particle Astrophysics, Institute of High Energy Physics, Chinese Academy of Sciences, Beijing 100049, People’s Republic of China}
\affiliation{TIANFU Cosmic Ray Research Center, Chengdu 610213, People’s Republic of China}
\email{guoyq@ihep.ac.cn}

\author{Youliang Feng}
\altaffiliation{Correspondence: \href{mailto:fengyouliang@utibet.edu.cn}{fengyouliang@utibet.edu.cn}}
\affiliation{The Key Laboratory of Cosmic Rays (Xizang University), Ministry of Education, Lhasa 850000, People’s Republic of China}
\email{fengyouliang@utibet.edu.cn}

\begin{abstract}
  Long-duration gamma-ray bursts (GRBs) observed by Swift-BAT and Fermi-GBM exhibit systematic differences in their redshift distributions, spectral properties, durations, and energetics. We investigate whether these differences can be explained by instrumental selection effects acting on a common intrinsic population. Using forward modeling, we compare a broken-power-law luminosity function with a model that additionally includes a low-luminosity Gaussian component, accounting for each instrument's response, trigger selection, and spectral-fitting procedures. The two-component model improves agreement with several observed distributions, although discrepancies remain. The low-luminosity component contributes primarily to the nearby, low-luminosity end of the simulated BAT sample and is less prominent in the GBM sample because of its softer spectrum and weak emission within GBM's trigger energy band. These results show how instrumental selection and measurement procedures shape the observed differences between the two samples. Under the adopted two-component population and spectral model, the GRB contribution to the extragalactic gamma-ray background intensity peaks at approximately $0.1\%$ around $1\,\mathrm{MeV}$. Our framework connects observations from both instruments to a common underlying GRB population while accounting for selection effects, providing a basis for future population and cosmological studies.
\end{abstract}

\section{Introduction} 

  Gamma-ray bursts (GRBs) are among the most luminous electromagnetic explosions in the Universe. Their prompt X-ray and gamma-ray emission spans timescales from milliseconds to thousands of seconds, and the most energetic events release isotropic-equivalent energies exceeding $10^{54}$ erg \citep{Kumar2015}.
  GRBs are conventionally classified by their observed duration into long ($T_{90} \geq 2$ s) and short ($T_{90}<2$~s) bursts \citep{Kouveliotou1993}, generally associated with massive-star collapse and compact binary mergers, respectively \citep{Woosley2006, Kouveliotou1993, Abbott2017}. GRBs provide laboratories for studying relativistic jets, particle acceleration, and high-energy radiation processes \citep{Gehrels2009}. Their extreme luminosities enable their detection at cosmological distances, including a burst with a photometric redshift of $z \sim 9.4$ \citep{Cucchiara2011}, making them promising probes of cosmic star formation and reionization \citep{Wijers1998,Robertson2012}. Empirical correlations involving their spectral peak energies, isotropic-equivalent energies, and peak luminosities, such as the Amati and Yonetoku relations, have also been explored as cosmological tools \citep{Amati2002,Yonetoku2004,Li2023}. Using GRBs for population and cosmological studies requires characterizing their intrinsic population properties while accounting for the observational selection effects that shape the detected samples.

  The Burst and Transient Source Experiment (BATSE) aboard the Compton Gamma Ray Observatory (CGRO) established one of the first large GRB catalogs, detecting more than 2700 GRBs \citep{Kaneko2006}. The Gamma-ray Burst Monitor (GBM) aboard \textit{Fermi} provides broad energy coverage from approximately 8~keV to 40~MeV, enabling measurements of spectral curvature and the spectral peak energy \citep{Meegan2009,Gruber2014}. Its large GRB catalog provides a basis for population studies of prompt-emission properties \citep{vonKienlin2020,Mondal2026,Maccary2025}.

  The Burst Alert Telescope (BAT) aboard \textit{Swift} rapidly localizes GRBs, enabling multiwavelength follow-up with the X-ray Telescope (XRT), the Ultraviolet/Optical Telescope (UVOT), and ground-based facilities. These observations facilitate redshift measurements \citep{Gehrels2004}. Swift-BAT prompt-emission spectra are commonly analyzed over 15--150~keV, a narrower band than that of Fermi-GBM \citep{Barthelmy2005,Lien2016}. For many bursts, the spectral peak lies outside the BAT fitting band, and a simple power-law (PL) model adequately describes the spectrum within that band \citep{Sakamoto2011,Lien2016}.

  The Swift-BAT and Fermi-GBM GRB catalogs provide complementary samples for population studies. The probability that a burst enters either catalog depends on its properties and on the instrument's energy coverage, detector response, background, and trigger criteria. The catalogs can therefore show different distributions even if they sample the same intrinsic GRB population \citep{Palmerio2021}. As illustrated in Figures~\ref{fig:exp_alpha_flu} and~\ref{fig:exp_t90_z}, the two catalogs differ in their distributions of fitted spectral index, fluence, duration $T_{90}$, and redshift \citep{Pinter2024}.

  These distributions also depend on how the burst properties are measured. For example, the low-energy photon index from cutoff power-law (CPL) fits to Fermi-GBM spectra typically lies between $-0.9$ and $-0.8$, while the photon-index distribution from PL fits to Swift-BAT spectra peaks near $-1.6$ \citep{Gruber2014,Poolakkil2021,Sakamoto2011,Lien2016}. The CPL index describes the asymptotic low-energy slope, while the BAT PL index describes an effective slope across the BAT fitting band. The catalogs compared here are measured in different energy bands: 15--150~keV for Swift-BAT and 10--1000~keV for Fermi-GBM. Duration measurements depend on the adopted energy band, and the redshift distributions reflect which bursts receive follow-up and yield a redshift measurement.
  
  Among GRBs with measured redshifts, the Swift-BAT sample contains a larger fraction of bursts with low isotropic-equivalent peak luminosities than the Fermi-GBM sample, while their isotropic-equivalent energy distributions overlap substantially (Figure~\ref{fig:exp_lp_eiso}). Previous studies have proposed a low-luminosity GRB component \citep{Liang2007,Virgili2009}. In a forward-modeling analysis of Swift-BAT observations, \citet{2026ChPhC..50g5106X} found that a three-segment PL luminosity function better reproduced the low-luminosity end of the observed distribution than a two-segment model. 
  This motivates us to compare a broken power-law (BPL) luminosity function with one supplemented by a low-luminosity Gaussian component (LLGC), and to examine how instrumental selection shapes their predicted observational distributions.

  The intrinsic GRB population also provides a basis for estimating the contribution of GRB prompt emission to the extragalactic gamma-ray background (EGB), including emission from bursts below instrumental detection thresholds. This contribution depends on the GRB luminosity function, event rate, and prompt-emission spectrum.
  Previous studies have explored the GRB contribution under different assumptions about the emission. Using EGRET observations, \citet{Ando2008} estimated a contribution of order $0.1\%$ to the EGB at GeV energies. \citet{2020ApJ...901..106Y} investigated the contribution of a phenomenological high-energy prompt component to the isotropic gamma-ray background (IGRB), while \citet{Min2024} considered afterglow emission.
 
  In this work, we consider BPL-only and BPL+LLGC descriptions of the intrinsic long-GRB population. For each model, we generate a common synthetic population and forward-model its detection by Swift-BAT and Fermi-GBM. We compare the resulting simulated observables with the corresponding measurements and examine how adding the low-luminosity component changes the predicted distributions. We also use the full intrinsic population of the BPL+LLGC model to estimate the diffuse prompt-emission intensity and compare it with measurements of the EGB. Section~2 describes the methods and observational samples, Section~3 presents the results, and Section~4 discusses their implications and limitations and summarizes our conclusions.

\section{Methods and Data}

   Our simulations build on the GodEyes Monte Carlo framework, originally developed for GRB population synthesis and high-energy emission studies \citep{2020ApJ...900...67K,2020ApJ...901..106Y,Xin2021} and later applied separately to Fermi-GBM and Swift-BAT observations \citep{2026ApJ..1001...76S,2026ChPhC..50g5106X}. The framework traces each synthetic burst from its intrinsic properties to its simulated observational measurements, accounting for cosmological transformations, detector response, trigger selection, and spectral fitting. Below, we describe the population model and its implementation for a joint analysis of the two instruments.

\subsection{Intrinsic GRB Population}

  For each simulated burst, we sample the redshift and isotropic-equivalent peak luminosity from a joint distribution determined by the GRB formation rate and luminosity function. A spectral model and empirical relations then specify the burst's spectral and temporal properties.
  
\subsubsection{Luminosity Function and GRB Formation Rate}

  The joint probability density for redshift $z$ and isotropic-equivalent peak luminosity $L_{\mathrm p}$ is proportional to the differential observer-frame GRB rate \citep{Porciani2001,Wanderman2010},
  \begin{equation}
    \frac{\mathrm{d}^2\dot{N}}{\mathrm{d}z\,\mathrm{d}L_{\mathrm p}}
    =
    \frac{R_{\mathrm{GRB}}(z)}{1+z}
    \frac{\mathrm{d}V}{\mathrm{d}z}
    \Phi(L_{\mathrm p}),
  \end{equation}
  where $R_{\mathrm{GRB}}(z)$ is the GRB formation rate per unit comoving volume and per unit source-frame time, $\mathrm{d}V/\mathrm{d}z$ is the all-sky differential comoving volume element, and $\Phi(L_{\mathrm p})$ is the normalized probability density per unit peak luminosity. The factor $(1+z)^{-1}$ converts the source-frame rate to the observer frame.
  
  We consider two luminosity-function models: a BPL-only model, described by $\Phi_{\mathrm{BPL}}$, and a BPL+LLGC model that combines this functional form with a low-luminosity Gaussian component. The latter is motivated by previous studies of low-luminosity GRBs \citep{Liang2007,Virgili2009} and takes the form  
  \begin{equation}
    \Phi(L_{\mathrm p})
    =
    (1-f_{\mathrm G})\Phi_{\mathrm{BPL}}(L_{\mathrm p})
    +
    f_{\mathrm G}\Phi_{\mathrm G}(L_{\mathrm p}).
  \end{equation}

  Both components are normalized over the peak-luminosity range $10^{49}$--$10^{55}\,\mathrm{erg\,s^{-1}}$. The mixture weight $f_{\mathrm G}$ gives the fraction of simulated bursts drawn from the low-luminosity component within this range.

  The BPL component takes the form \citep{Wanderman2010}
  \begin{equation}
    \Phi_{\mathrm{BPL}}(L_{\mathrm p})
    =
    A_{\mathrm{BPL}}
    \begin{cases}
      (L_{\mathrm p}/L_{\mathrm b})^{a_1},
      & L_{\mathrm p}\leq L_{\mathrm b},\\
      (L_{\mathrm p}/L_{\mathrm b})^{a_2},
      & L_{\mathrm p}>L_{\mathrm b},
    \end{cases}
  \end{equation}
  where $L_{\mathrm b}$ is the break luminosity, $a_1$ and $a_2$ are the PL indices below and above the break, respectively, and $A_{\mathrm{BPL}}$ is the normalization constant.
  Both models use the same BPL parameters: $L_{\mathrm b}=3.16\times10^{52}\,\mathrm{erg\,s^{-1}}$, $a_1=-1.35$, and $a_2=-1.80$.

  For the low-luminosity component, a Gaussian in $\ell=\log_{10}[L_{\mathrm p}/(\mathrm{erg\,s^{-1}})]$ gives the probability density per unit $L_{\mathrm p}$,
  \begin{equation}
    \Phi_{\mathrm G}(L_{\mathrm p})
    =
    \frac{A_{\mathrm G}}{L_{\mathrm p}}
    \exp\left[-\frac{(\ell-\mu_{\mathrm G})^2}{2\sigma_{\mathrm G}^2}\right],
  \end{equation}
  where the factor $1/L_{\mathrm p}$ arises from the change of variable from $\ell$ to $L_{\mathrm p}$, and $A_{\mathrm G}$ normalizes the density over the adopted luminosity range. Before truncation, the Gaussian in $\ell$ has mean $\mu_{\mathrm G}=48.8$ and standard deviation $\sigma_{\mathrm G}=0.38$. We tested several parameter combinations and adopted these values because they yielded good overall agreement between the simulated and observed distributions.

  Both luminosity components share the same redshift evolution. The comoving GRB formation rate density follows a BPL in $1+z$ \citep{Wanderman2010},
  \begin{equation}
    R_{\mathrm{GRB}}(z)
    =
    R_0
    \begin{cases}
      (1+z)^{n_1}, & z\leq z_c,\\
      (1+z_c)^{n_1-n_2}(1+z)^{n_2}, & z>z_c,
    \end{cases}
  \end{equation}
  where $R_0$ is the comoving GRB formation rate density at $z=0$, $z_c$ is the break redshift, and $n_1$ and $n_2$ are the PL indices below and above the break, respectively. The rate model uses $z_c=3.3$, $n_1=1.1$, and $n_2=-0.6$. The simulated redshift range is $0.01\leq z\leq9.0$.

  For a flat $\Lambda$CDM cosmology, the all-sky differential comoving volume element is \citep{Hogg1999}
  \begin{equation}
  \begin{aligned}
    \frac{\mathrm{d}V}{\mathrm{d}z}
    &=
    \frac{4\pi c\,d_L^2(z)}{(1+z)^2H(z)},\\
    H(z)&=H_0\sqrt{\Omega_m(1+z)^3+\Omega_\Lambda},
  \end{aligned}
  \end{equation}
  where $c$ is the speed of light, $d_L(z)$ is the luminosity distance, and $H(z)$ is the Hubble parameter. The adopted cosmological parameters are $H_0=72\,\mathrm{km\,s^{-1}\,Mpc^{-1}}$, $\Omega_m=0.3$, and $\Omega_\Lambda=0.7$.

\subsubsection{Spectral and Temporal Properties}
\label{sec:spectral-temporal}

  For both population models, we assign spectral and temporal properties using the same prescriptions described below.
  These prescriptions also apply to both luminosity components of the BPL+LLGC model. 
  The observer-frame peak energy follows from the empirical peak-energy--luminosity relation \citep{Yonetoku2004},
  \begin{equation}
    E_{\mathrm{pk}}^{\mathrm{obs}}
    =
    \frac{450~\mathrm{keV}}{1+z}
    \left(\frac{L_{\mathrm p}}{10^{52}~\mathrm{erg\,s^{-1}}}\right)^{0.33}
    10^\delta,
  \end{equation}
  where $450~\mathrm{keV}$ is the rest-frame normalization at $L_{\mathrm p}=10^{52}~\mathrm{erg\,s^{-1}}$, and $\delta$ is a Gaussian scatter term with zero mean and a standard deviation of $0.25$ dex.

  The isotropic-equivalent energy $E_{\mathrm{iso}}$ is related to the peak luminosity by \citep{Kakuwa2012,QiLu2012}
  \begin{equation}
  \begin{aligned}
    \log_{10}\left(\frac{E_{\mathrm{iso}}}{10^{52}~\mathrm{erg}}\right)
    &= 0.93\log_{10}\left(
    \frac{L_{\mathrm p}}{10^{52}~\mathrm{erg\,s^{-1}}}\right)\\
    &\quad + 0.56 + \delta_{\mathrm{iso}},
  \end{aligned}
  \end{equation}
  where $\delta_{\mathrm{iso}}$ denotes the scatter in the relation.

  The observer-frame duration $T_{90}^{\mathrm{obs}}$ follows from $E_{\mathrm{iso}}$ and the average isotropic-equivalent luminosity $L_{\mathrm{ave}}$,
  \begin{equation}
  \begin{aligned}
    T_{90}^{\mathrm{obs}} &= (1+z)\frac{E_{\mathrm{iso}}}{L_{\mathrm{ave}}},\\
    L_{\mathrm{ave}} &= f_{\mathrm{ave}}L_{\mathrm p},
  \end{aligned}
  \end{equation}
  where $f_{\mathrm{ave}}$ is the ratio of average to peak luminosity, sampled with a reference mean of $0.31$ and a logarithmic scatter of $0.10$ dex.

  The differential photon flux at Earth is modeled as a CPL with the observer-frame peak energy $E_{\mathrm{pk}}^{\mathrm{obs}}$ \citep{Gruber2014},
  \begin{equation}
  \begin{aligned}
    N_{\mathrm{CPL}}(E)
    &= J_{0,\mathrm{CPL}}
    \left(\frac{E}{E_{\mathrm{piv}}}\right)^{\alpha_{\mathrm{CPL}}}\\
    &\quad\times
    \exp\left[-\frac{(\alpha_{\mathrm{CPL}}+2)E}
    {E_{\mathrm{pk}}^{\mathrm{obs}}}\right],
  \end{aligned}
  \end{equation}
  where $E$ is the observer-frame photon energy, $J_{0,\mathrm{CPL}}$ is the spectral normalization, $\alpha_{\mathrm{CPL}}$ is the low-energy photon index, and $E_{\mathrm{piv}}=100~\mathrm{keV}$ is the pivot energy. For $\alpha_{\mathrm{CPL}}>-2$, the spectral energy distribution $E^2N_{\mathrm{CPL}}(E)$ peaks at the observer-frame energy $E_{\mathrm{pk}}^{\mathrm{obs}}$.

\subsection{Instrument Simulation and Spectral Fitting}

  For detector $i$, the expected signal count rate in the energy interval $[E_{\min},E_{\max}]$ is 
  \begin{equation}
    n_{\mathrm{s},i}
    =
    \int_{E_{\min}}^{E_{\max}}
    N_{\mathrm{CPL}}(E)A_i(E,\theta_i)\,\mathrm{d}E,
  \end{equation}
  where $N_{\mathrm{CPL}}(E)$ is the observer-frame differential photon flux at Earth and $A_i(E,\theta_i)$ is the effective area at photon energy $E$ and incidence angle $\theta_i$. The expected signal and background counts follow from integrating their respective count rates over the relevant time window. The trigger criteria for Fermi-GBM and Swift-BAT are described below.

  For each triggered burst, the count used for spectral fitting in energy bin $j$ of detector $i$ is generated by drawing the signal and background counts independently from Poisson distributions,
  \begin{equation}
    C_{ij}
    =
    \mathcal{P}(N_{\mathrm{s},ij})
    +
    \mathcal{P}(N_{\mathrm{b},ij}),
  \end{equation}
  where $N_{\mathrm{s},ij}$ and $N_{\mathrm{b},ij}$ are the expected signal and background counts, respectively, and $\mathcal{P}(\lambda)$ denotes a Poisson draw with mean $\lambda$.

  The simulated count spectra are fitted with MINUIT \citep{James1975} by minimizing the Poisson deviance \citep{Cash1979},
  \begin{equation}
    D = 2\sum_{i,j}
    \left[
    \mu_{ij}-C_{ij}
    +C_{ij}\ln\left(\frac{C_{ij}}{\mu_{ij}}\right)
    \right],
  \end{equation}
  where $\mu_{ij}$ is the model-predicted total count, including the expected signal and background counts, in energy bin $j$ of detector $i$.
  For $C_{ij}=0$, the term $C_{ij}\ln(C_{ij}/\mu_{ij})$ is defined to be zero.

\subsubsection{Fermi-GBM Simulation}

  Fermi-GBM comprises 12 sodium iodide (NaI) detectors and two bismuth germanate (BGO) detectors \citep{Meegan2009}. The effective areas are obtained by interpolating the tabulated responses in energy and incidence angle \citep{Bissaldi2009}. The NaI detectors are used for triggering and spectral fitting. The BGO detectors contribute only to spectral fitting. In the simplified trigger model, a burst triggers when at least two NaI detectors reach a significance of $4\sigma$ in the 50--300~keV band within a 1.024~s window.

  For each triggered burst, the spectral fit uses up to three NaI detectors with the smallest incidence angles among those below $60^\circ$, together with the BGO detector at the smallest incidence angle \citep{Poolakkil2021}. The fitting ranges are 8--1000~keV for NaI and 100~keV--40~MeV for BGO. The simulated count spectra are fitted with the CPL model described in Section~\ref{sec:spectral-temporal}. The fit yields the low-energy photon index $\alpha_{\mathrm{CPL}}$, the observer-frame peak energy $E_{\mathrm{pk}}^{\mathrm{obs}}$, and the normalization $J_{0,\mathrm{CPL}}$, with statistical uncertainties reported at the $1\sigma$ level.

\subsubsection{Swift-BAT Simulation}

  The Swift-BAT simulation covers the 15--150~keV energy band. The effective area is obtained by interpolating between the responses at incidence angles of $0^\circ$ and $45^\circ$. The field of view is approximated by a cone with a half-opening angle of $39^\circ$, corresponding to approximately $1.4~\mathrm{sr}$ \citep{Barthelmy2005}. The adopted background count rate is $1.7\times10^4$ counts~s$^{-1}$ \citep{Gehrels2004}. For bursts within the field of view, the trigger significance is calculated from the total counts and expected background counts over the observer-frame duration $T_{90}^{\mathrm{obs}}$ \citep{Lien2014}. The simplified trigger model selects bursts with a significance above $6.5\sigma$.

  For each triggered burst, the simulated time-averaged count spectrum is fitted over 15--150~keV using a PL photon spectrum \citep{Sakamoto2011},
  \begin{equation}
    N_{\mathrm{PL}}(E)
    =
    J_{0,\mathrm{PL}}
    \left(\frac{E}{E_{\mathrm{piv}}}\right)^{\alpha_{\mathrm{PL}}},
  \end{equation}
  where $J_{0,\mathrm{PL}}$ is the spectral normalization, $\alpha_{\mathrm{PL}}$ is the fitted photon index, and $E_{\mathrm{piv}}=100~\mathrm{keV}$ is the pivot energy. Parameter uncertainties are estimated at the 90\% confidence level.

  The spectral normalization for the 1~s peak interval is obtained by scaling the time-averaged normalization by the peak-to-average luminosity ratio $L_{\mathrm p}/L_{\mathrm{ave}}$. A separate 1~s count spectrum is simulated at this normalization and fitted with the PL model. The 1~s peak photon flux is obtained by integrating the fitted photon spectrum over 15--150~keV \citep{Lien2016}.
  
  For both instruments, the only post-trigger cut on the simulated detections was $T_{90}^{\mathrm{obs}}>2\,\mathrm{s}$.

\subsection{Observational Samples}
\label{sec:observational-samples}

  The Fermi-GBM sample comprises 2,667 long GRBs detected from July 2008 to October 2024.
  We adopted $\alpha$ and $E_{\rm pk}$ from the cutoff power-law (COMP) fits in the Fermi GBM Burst Catalog\footnote{\url{https://heasarc.gsfc.nasa.gov/W3Browse/fermi/fermigbrst.html}}
  \citep{vonKienlin2020,Gruber2014,vonKienlin2014,Bhat2016}.
  Redshifts for 175 bursts were obtained from GRBweb\footnote{\url{https://user-web.icecube.wisc.edu/~grbweb_public/Summary_table.html}}.
  For 109 bursts, we adopted the COMP-based values of $L_{\rm p}$ and $E_{\rm iso}$ \citep[Table~5]{Poolakkil2021}.

  The Swift-BAT sample comprises 1,425 long GRBs detected from December 2004 to June 2025.
  We adopted the photon index and the 15--150\,keV energy fluence from the power-law fits in the Swift-BAT Gamma-Ray Burst Catalog\footnote{\url{https://swift.gsfc.nasa.gov/results/batgrbcat/}}
  \citep{Lien2016}.
  Redshifts for 399 bursts were obtained from the Swift-BAT redshift table\footnote{\url{https://swift.gsfc.nasa.gov/results/batgrbcat/summary_cflux/summary_general_info/GRBlist_redshift_BAT.txt}}.
  For these bursts, $E_{\rm iso}$ was calculated from the fluence and redshift, with a power-law $k$-correction to the rest-frame 1--10,000\,keV band. We adopted published values of $L_{\rm p}$ for 324 bursts \citep[Table~A1]{Lan2021}.

  For comparisons in Section~3, we divide the observed sample size for each observable by the adopted survey duration (16 yr for Fermi-GBM and 20 yr for Swift-BAT) to obtain its annual detection rate. We normalize the distribution of simulated detections to this rate and use the implied intrinsic event rate to scale the corresponding intrinsic distribution. 
 
  For each instrument, we compute $\chi^2/\mathrm{ndf}$ by comparing the observed distribution separately with the simulated detections from the BPL-only and BPL+LLGC models. We sum the squared bin differences divided by the combined observed and simulated counting variances over bins populated in both samples, with $\mathrm{ndf}$ equal to the number of included bins minus one for normalization.

\subsection{GRB Contribution to the EGB}
\label{sec:grb-egb}
  
  We estimate the GRB contribution to the EGB using the full intrinsic population of the BPL+LLGC model, including bursts below both instruments' detection thresholds. The sky-averaged differential photon intensity of GRB prompt emission is calculated as
  \begin{equation}
    I_{\mathrm{GRB}}(E) =
    \frac{1}{4\pi}\sum_{j=1}^{N_{\mathrm{sim}}}
    N_j(E)\,T_{90,j}^{\mathrm{obs}}\,w_j,
    \label{eq:grb_diffuse_intensity}
  \end{equation}
  where $N_j(E)$ is the time-averaged CPL differential photon flux at Earth, $T_{90,j}^{\mathrm{obs}}$ is the observer-frame duration, and $w_j$ is the observer-frame event rate represented by burst $j$.
 
  For the EGB calculation, we infer the all-sky long-GRB rate, $R_{\rm sky}$, by dividing the annual detection rate of the full long-GRB sample by the simulated detection efficiency. For Fermi-GBM, a detection rate of $166.7\,\mathrm{yr}^{-1}$ and an efficiency of $3.13\%$ give $R_{\rm sky}=5.33\times10^3\,\mathrm{yr}^{-1}$. Each burst in the full simulated population has weight $w_j=R_{\rm sky}/N_{\rm sim}$, with $R_{\rm sky}$ expressed in $\mathrm{s}^{-1}$. For comparison, we apply the all-sky rate inferred from Swift-BAT, $8.03\times10^3\,\mathrm{yr}^{-1}$, to the same simulated population.
  For the low-luminosity component, we restrict the sum to bursts in that component.
  We quantify the fractional contribution at each energy as $I_{\mathrm{GRB}}(E)/I_{\mathrm{ref}}(E)$, where $I_{\mathrm{ref}}(E)$ is the smoothed reference intensity derived from EGB measurements.

\section{Results}

  We compare the BPL-only and BPL+LLGC predictions with observations from both instruments, followed by the diffuse prompt-emission prediction for the BPL+LLGC model.   

\subsection{Luminosity and Redshift}

  \begin{figure*}[!htp]
    \centering
    \includegraphics[width=0.49\textwidth,trim=6mm 0mm 6mm 0mm,clip]{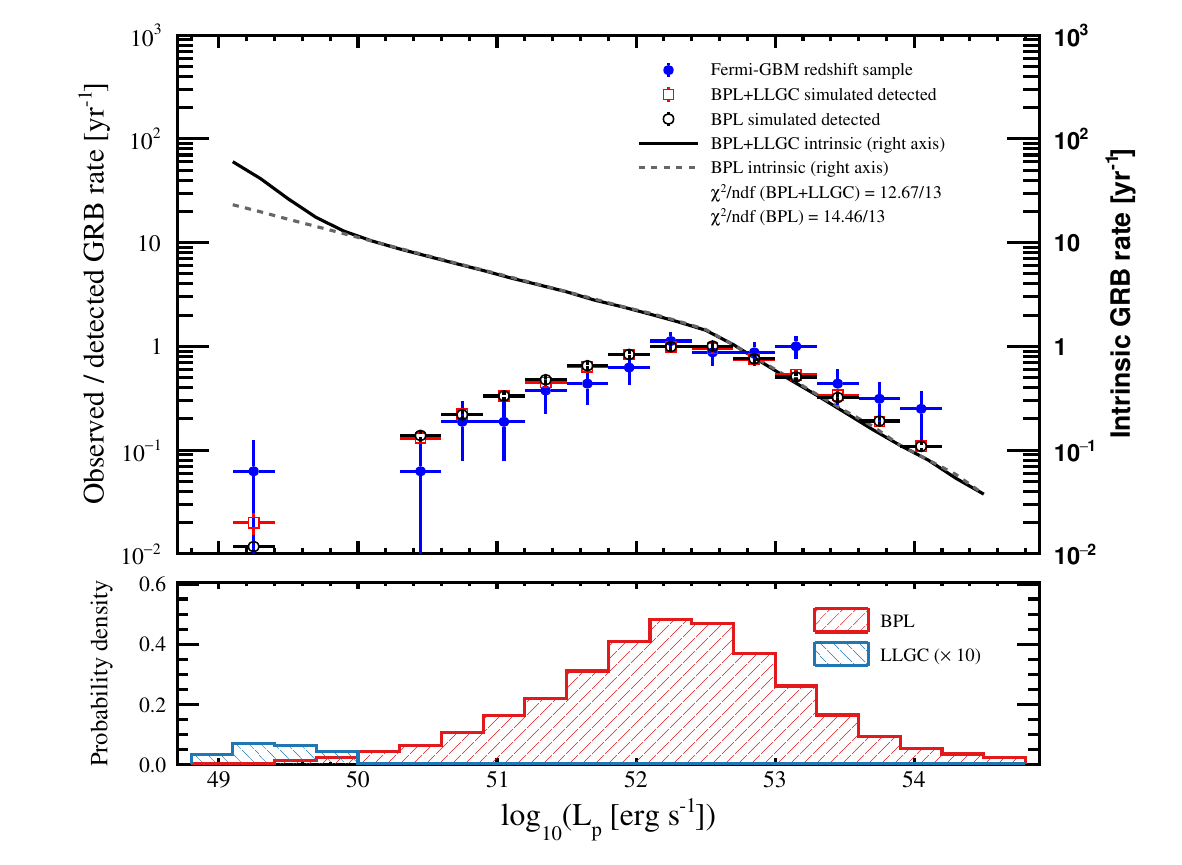}
    \hfill
    \includegraphics[width=0.49\textwidth,trim=6mm 0mm 6mm 0mm,clip]{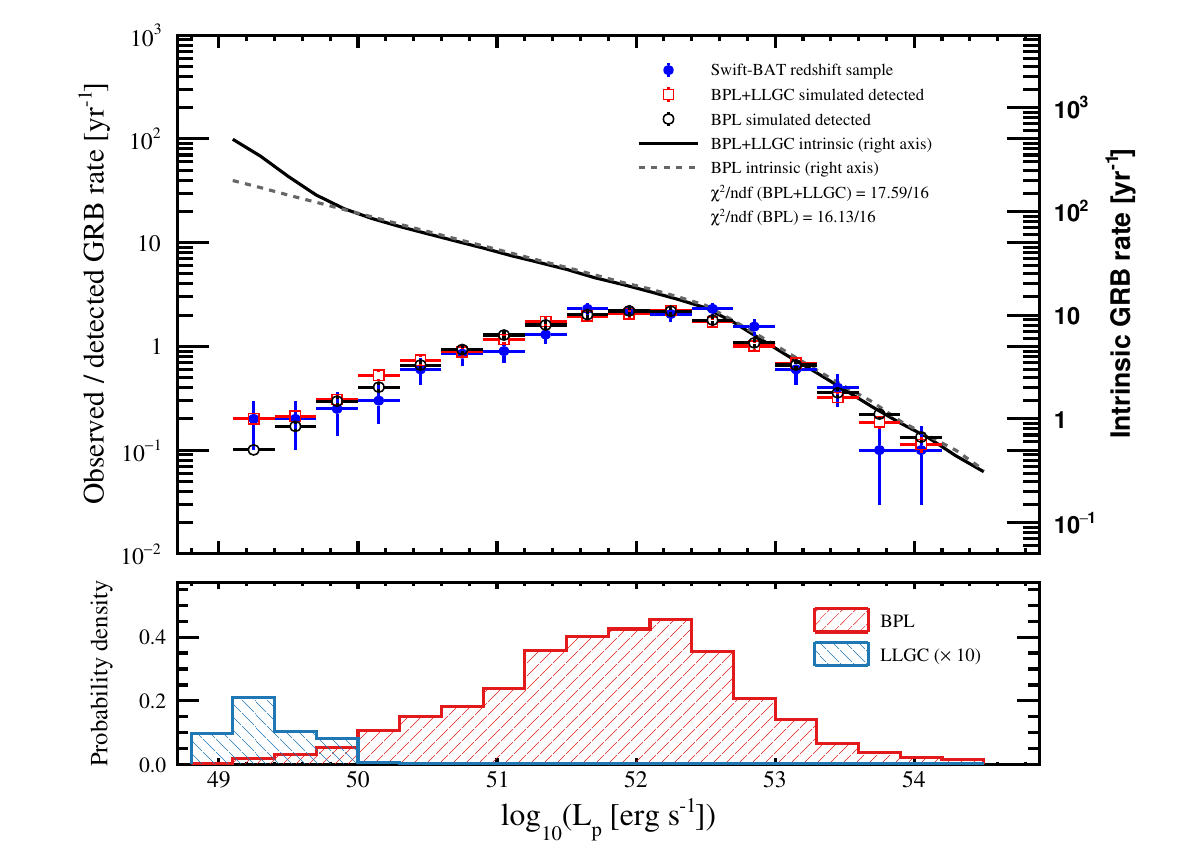}
    \caption{ Distributions of isotropic-equivalent peak luminosity $L_{\rm p}$ for Fermi-GBM (left column) and Swift-BAT (right column). Upper panels: Blue markers with error bars show the observed rates for GRBs with measured redshifts. Open red squares and open black circles show the simulated detection rates for the BPL+LLGC and BPL-only models, respectively (left-hand axes). The solid black and dashed gray curves show the corresponding intrinsic rates (right-hand axes). The legends give $\chi^2/\mathrm{ndf}$ for each comparison. Lower panels: Red and blue hatched histograms show the contributions of the BPL and LLGC components, respectively, to the probability density of the detected BPL+LLGC sample. The LLGC contribution is multiplied by 10 for visibility.}
    \label{fig:lp}
  \end{figure*}
  
  \begin{figure*}[!htp]
    \centering
    \includegraphics[width=0.49\textwidth,trim=6mm 0mm 6mm 0mm,clip]{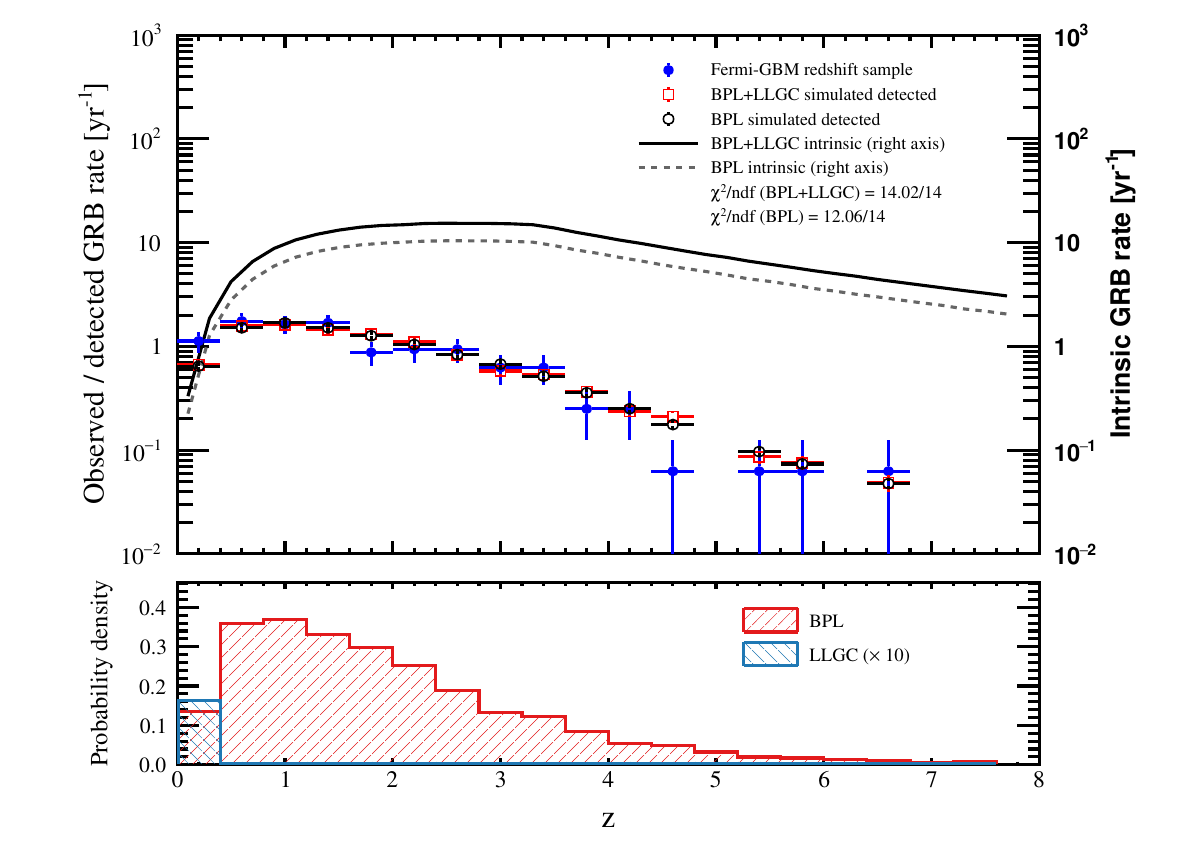}
    \hfill
    \includegraphics[width=0.49\textwidth,trim=6mm 0mm 6mm 0mm,clip]{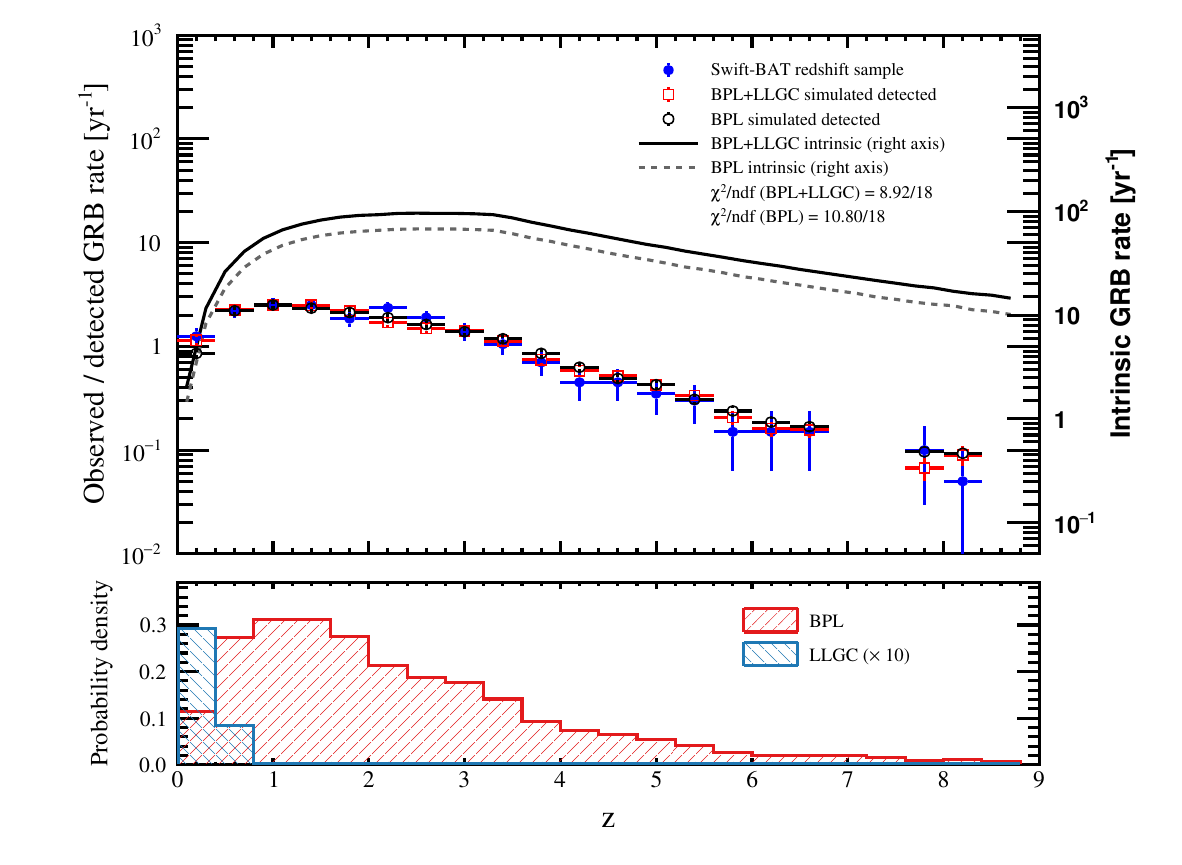}
    \caption{
    Redshift distributions for Fermi-GBM (left column) and Swift-BAT (right column). Upper panels: Blue markers with error bars show the observed rates for GRBs with measured redshifts. Open red squares and open black circles show the simulated detection rates for the BPL+LLGC and BPL-only models, respectively (left-hand axes). The solid black and dashed gray curves show the corresponding intrinsic rates (right-hand axes). The legends give $\chi^2/\mathrm{ndf}$ for each comparison. Lower panels: Red and blue hatched histograms show the contributions of the BPL and LLGC components, respectively, to the probability density of the detected BPL+LLGC sample. The LLGC contribution is multiplied by 10 for visibility.
    }
    \label{fig:redshift}
  \end{figure*}
 
  Figures~\ref{fig:lp} and~\ref{fig:redshift} show the distributions of isotropic-equivalent peak luminosity $L_{\mathrm p}$ and redshift $z$, respectively. The observed distributions include only bursts with measured redshifts.
  Both models broadly reproduce the shapes of the observed peak-luminosity and redshift distributions. Relative to the intrinsic population, instrumental selection favors more luminous and nearby bursts, shifting the detected samples toward higher luminosities and lower redshifts.
  
  After trigger selection, bursts drawn from the low-luminosity component contribute primarily to the low-$L_{\mathrm p}$ end of the simulated Swift-BAT sample, as shown in Figure~\ref{fig:lp}. Their contribution to the simulated Fermi-GBM sample is smaller. This difference illustrates how the same low-luminosity component appears in the two samples after applying their respective trigger criteria.
  
  In both simulated samples, detected bursts from the low-luminosity component are concentrated at low redshifts, as shown in Figure~\ref{fig:redshift}. Because the two luminosity components share the same intrinsic redshift evolution, this concentration results from the preferential detection of nearby low-luminosity bursts rather than a different assumed redshift evolution.
  
  The BPL-only and BPL+LLGC predictions are similar over most of the detected luminosity and redshift ranges. Adding the LLGC slightly lowers the reported $\chi^2/\mathrm{ndf}$ for the GBM luminosity and BAT redshift distributions, but slightly increases it for the BAT luminosity and GBM redshift distributions. Thus, its effect on the overall agreement with these observed distributions is modest and not uniform.

\subsection{Spectral and Temporal Properties}

  \begin{figure*}[!htp]
    \centering
    \includegraphics[width=0.49\textwidth,trim=6mm 0mm 6mm 0mm,clip]{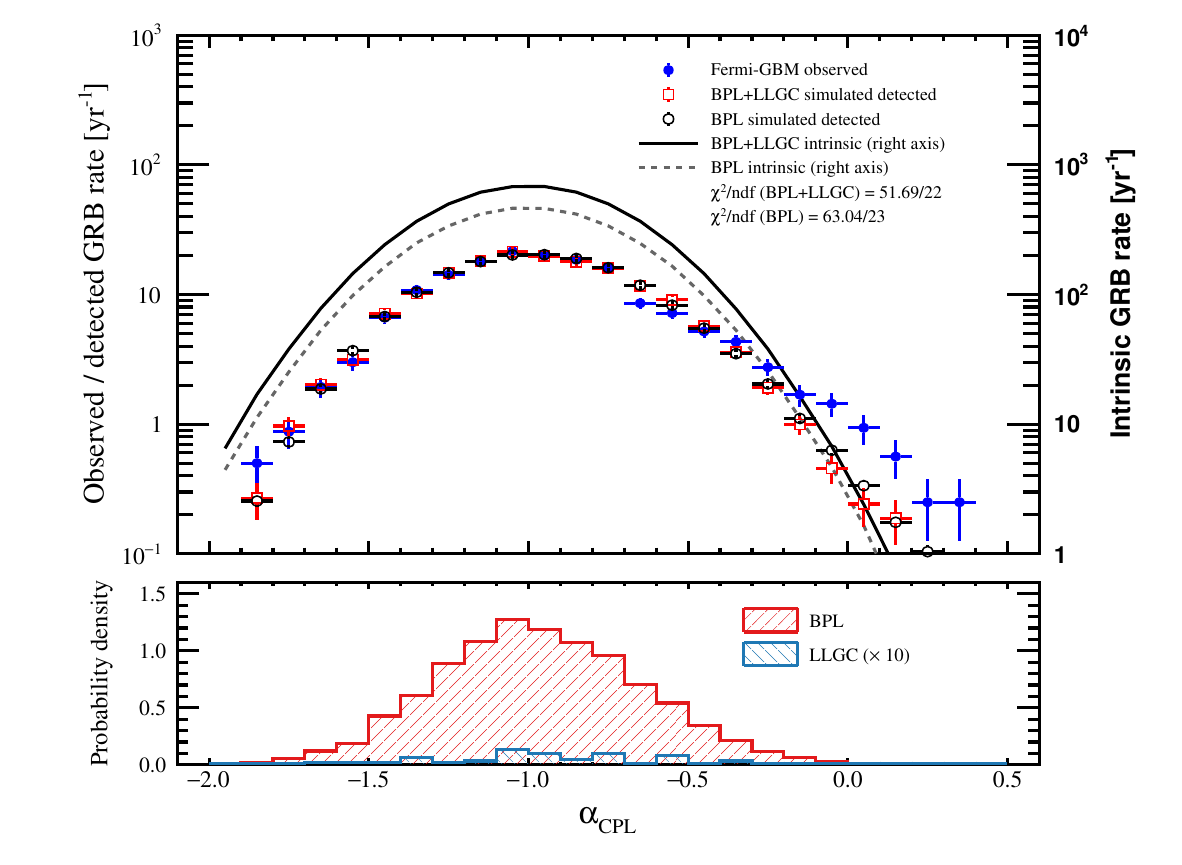}
    \hfill
    \includegraphics[width=0.49\textwidth,trim=6mm 0mm 6mm 0mm,clip]{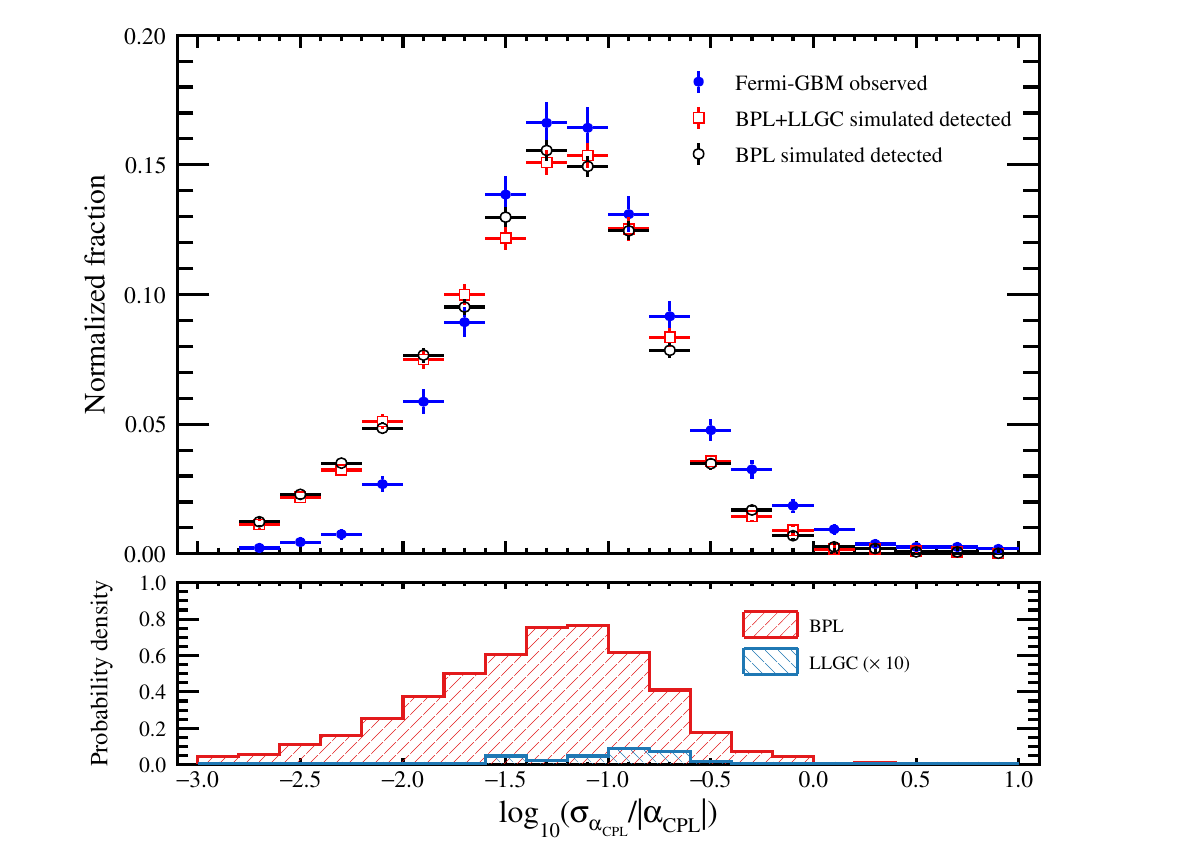}
    \vspace{-1mm}
    \includegraphics[width=0.49\textwidth,trim=6mm 0mm 6mm 0mm,clip]{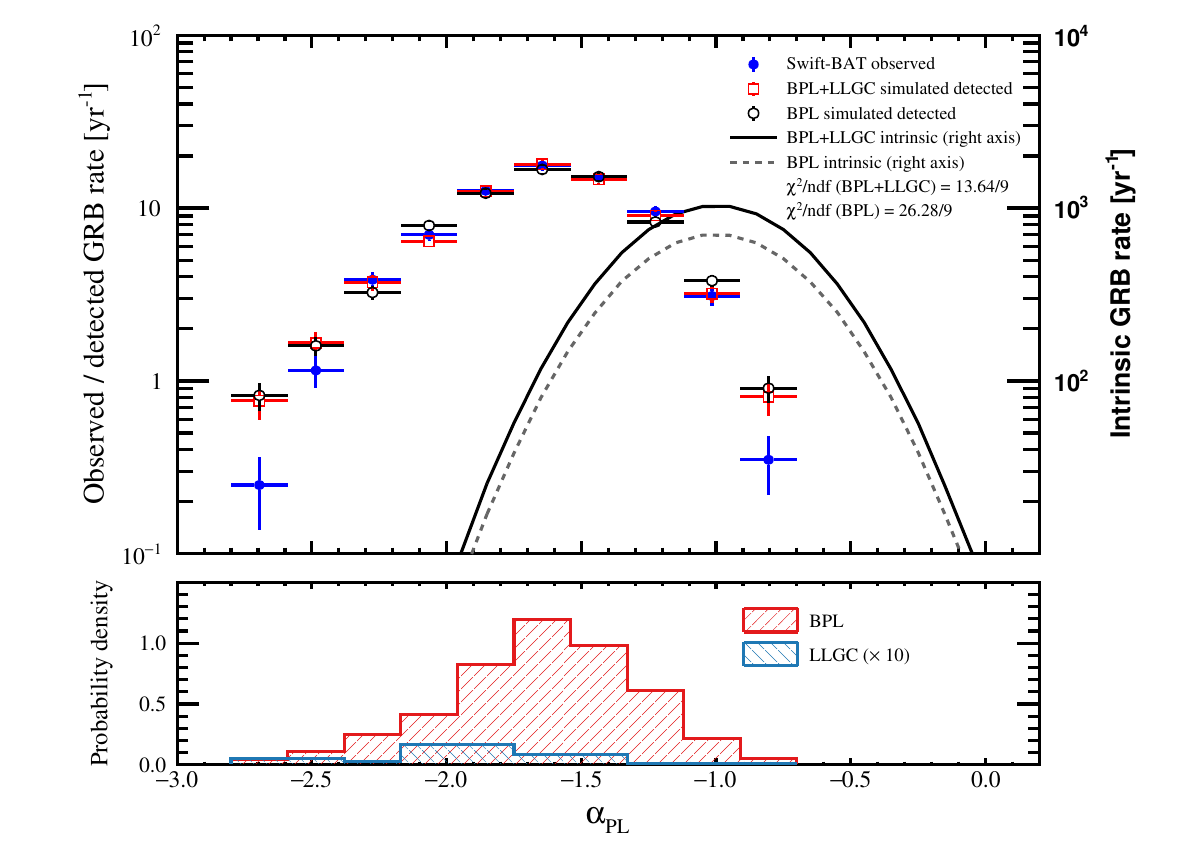}
    \hfill
    \includegraphics[width=0.49\textwidth,trim=6mm 0mm 6mm 0mm,clip]{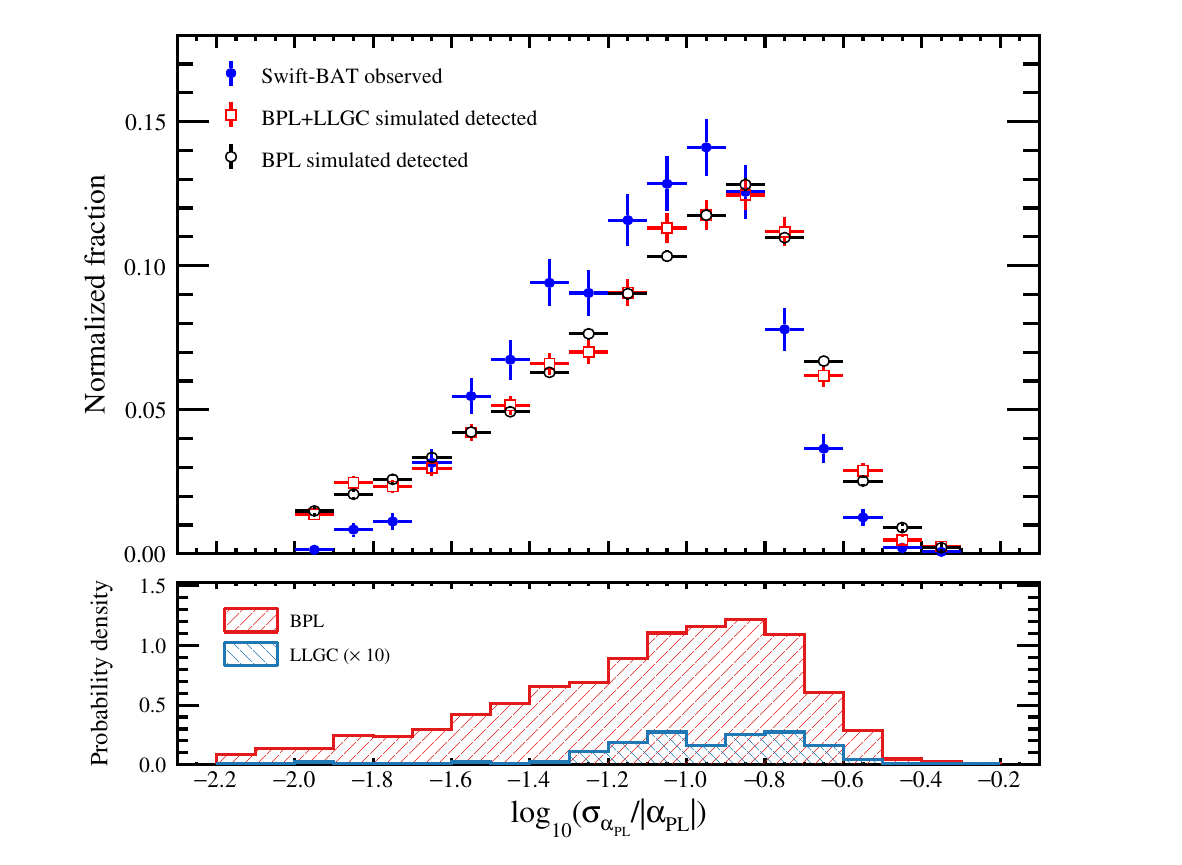}
    \caption{
     Distributions of fitted photon indices (left) and their relative uncertainties (right) for Fermi-GBM (top) and Swift-BAT (bottom). In each upper panel, blue points show observations; open red squares and open black circles show simulated detections for BPL+LLGC and BPL-only, respectively. The index distributions are shown as annual rates (left axes), while the uncertainty distributions are shown as normalized fractions. Solid black and dashed gray curves show the intrinsic CPL low-energy index distributions for the two models (right axes), including in the BAT panels. Legends report $\chi^2/\mathrm{ndf}$ for the index comparisons. Lower panels show the BPL (red) and LLGC (blue) contributions to the probability density of the detected BPL+LLGC sample; the LLGC contribution is multiplied by 10 for visibility.
    }
    \label{fig:alpha}
  \end{figure*}

  \begin{figure*}[!htp]
    \centering
    \includegraphics[width=0.49\textwidth,trim=6mm 0mm 6mm 0mm,clip]{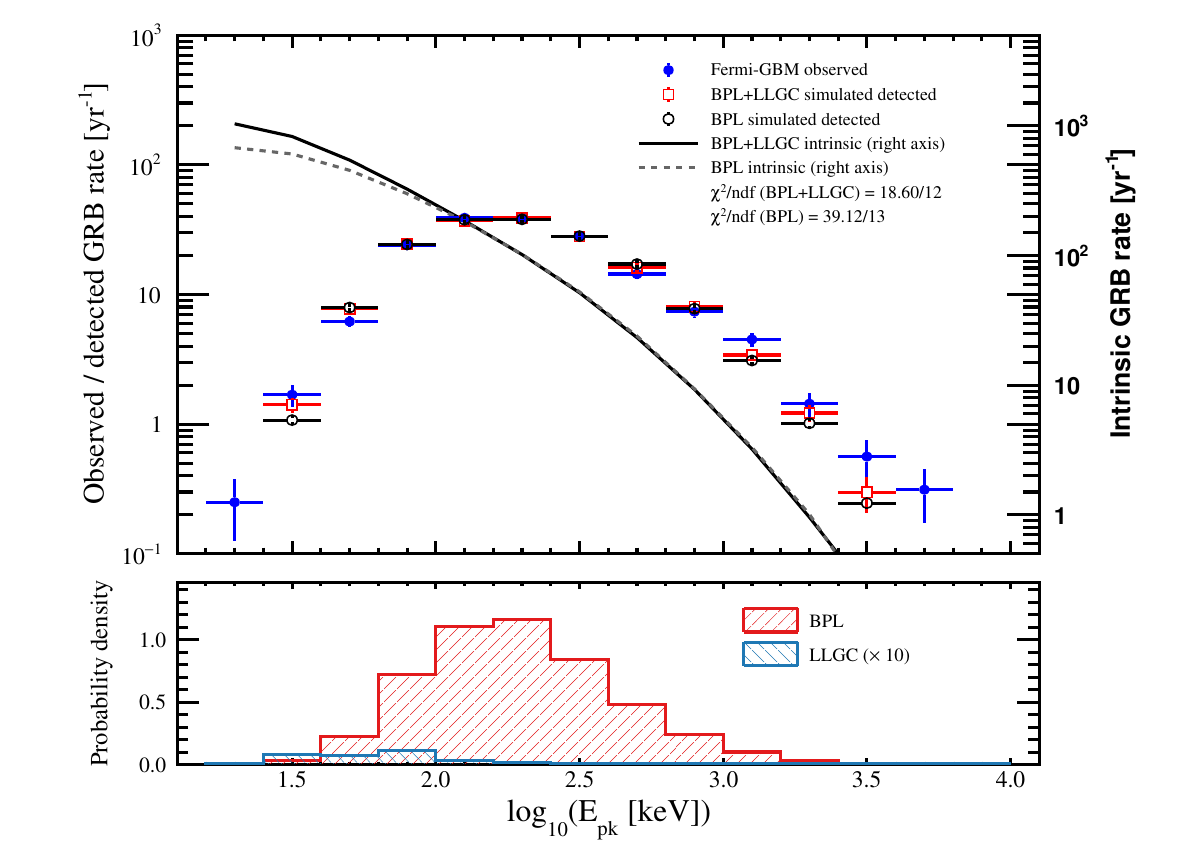}
    \hfill
    \includegraphics[width=0.49\textwidth,trim=6mm 0mm 6mm 0mm,clip]{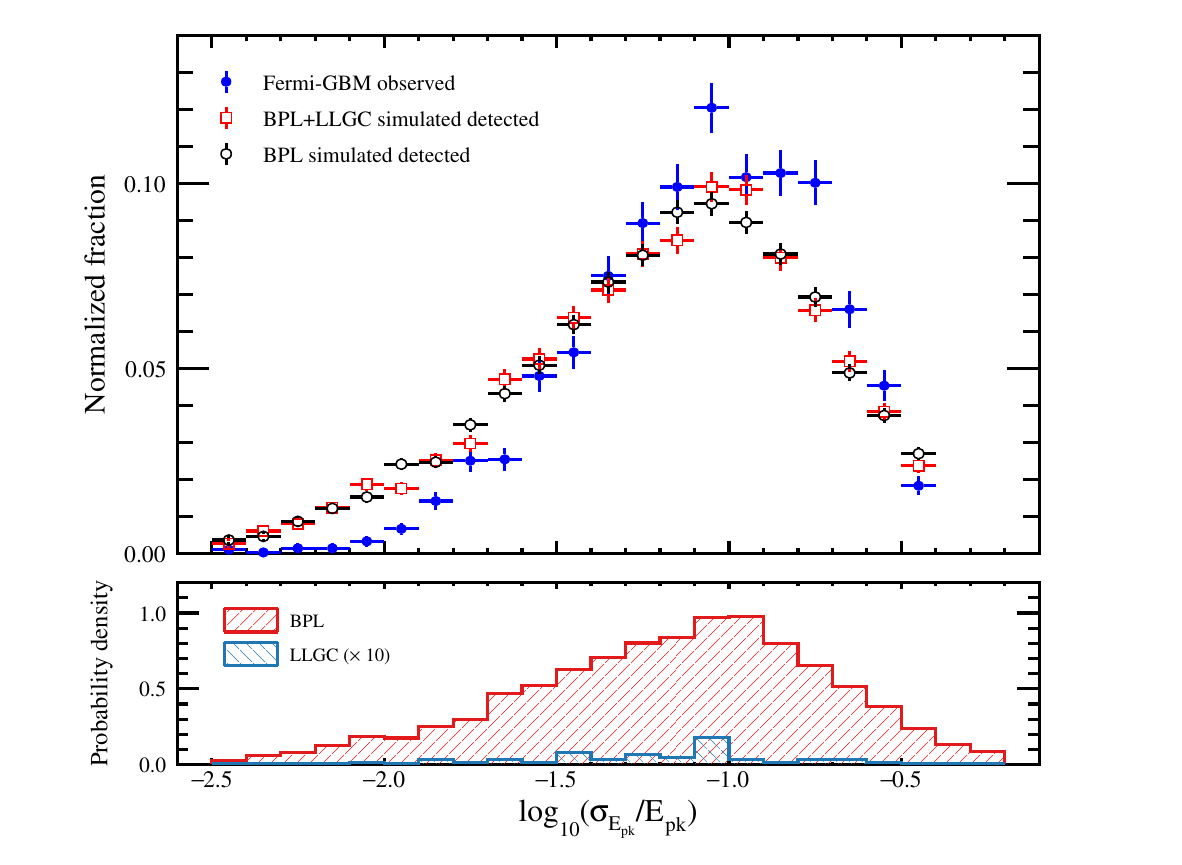}
    \caption{
    Distributions of fitted observer-frame spectral peak energies $E_{\mathrm{pk}}$ (left) and their relative uncertainties (right) for Fermi-GBM. In each upper panel, blue points show observations; open red squares and open black circles show simulated detections for BPL+LLGC and BPL-only, respectively. The peak-energy distributions are shown as annual rates (left axis), while the uncertainty distributions are shown as normalized fractions. Solid black and dashed gray curves show the corresponding intrinsic observer-frame peak-energy distributions (right axis). The legend reports $\chi^2/\mathrm{ndf}$ for the peak-energy comparisons. Lower panels show the BPL (red) and LLGC (blue) contributions to the probability density of the detected BPL+LLGC sample.
    }
    \label{fig:epk}
  \end{figure*}

   \begin{figure*}[!htp]
    \centering
    \includegraphics[width=0.49\textwidth,trim=6mm 0mm 6mm 0mm,clip]{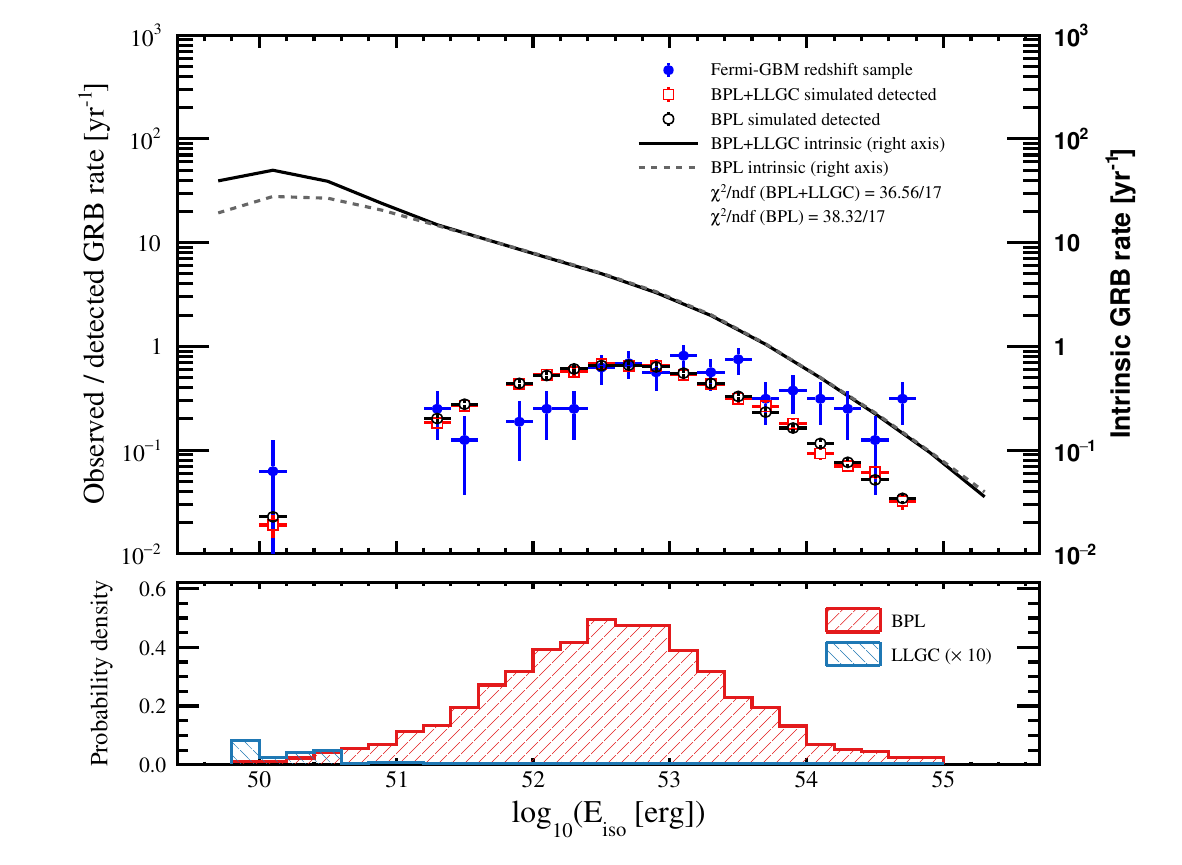}
    \hfill
    \includegraphics[width=0.49\textwidth,trim=6mm 0mm 6mm 0mm,clip]{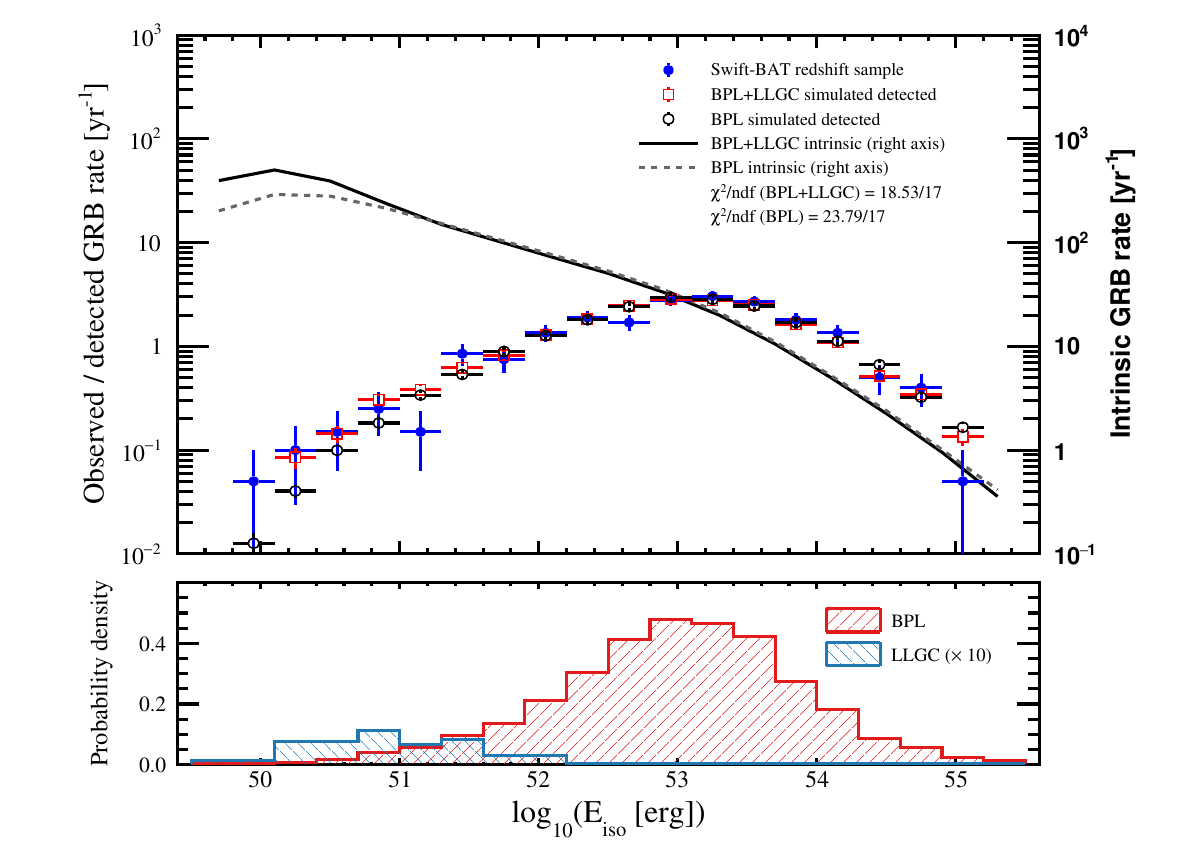}
    \caption{
    Isotropic-equivalent energy $E_{\mathrm{iso}}$ distributions for Fermi-GBM (left) and Swift-BAT (right). Upper panels: Blue points show the observed rates for GRBs with measured redshifts; open red squares and open black circles show simulated detection rates for BPL+LLGC and BPL-only, respectively (left axes). Solid black and dashed gray curves show the corresponding intrinsic rates (right axes). Legends report $\chi^2/\mathrm{ndf}$. Lower panels: Contributions of the BPL (red) and LLGC (blue, multiplied by 10) to the probability density of the detected BPL+LLGC sample.
    }
    \label{fig:eiso}
  \end{figure*}

  \begin{figure*}[!htp]
    \centering
    \includegraphics[width=0.49\textwidth,trim=6mm 0mm 6mm 0mm,clip]{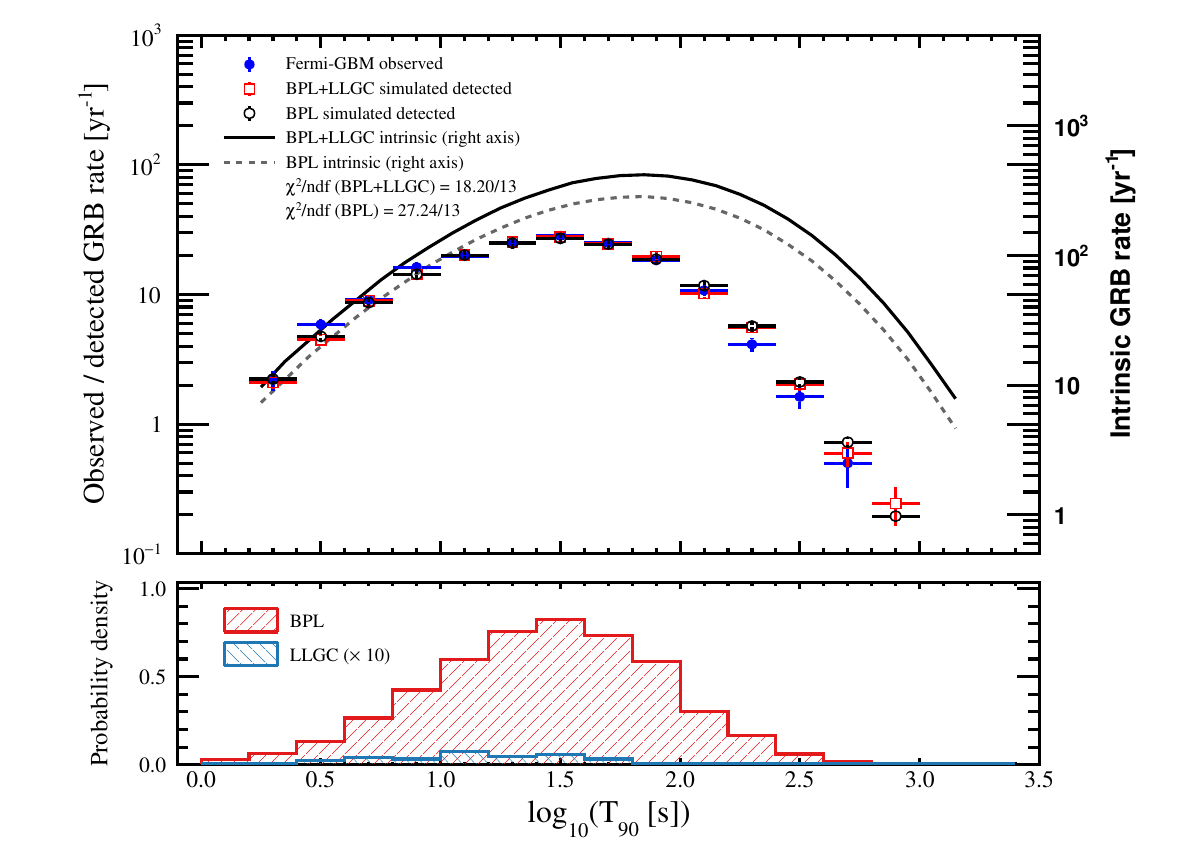}
    \hfill
    \includegraphics[width=0.49\textwidth,trim=6mm 0mm 6mm 0mm,clip]{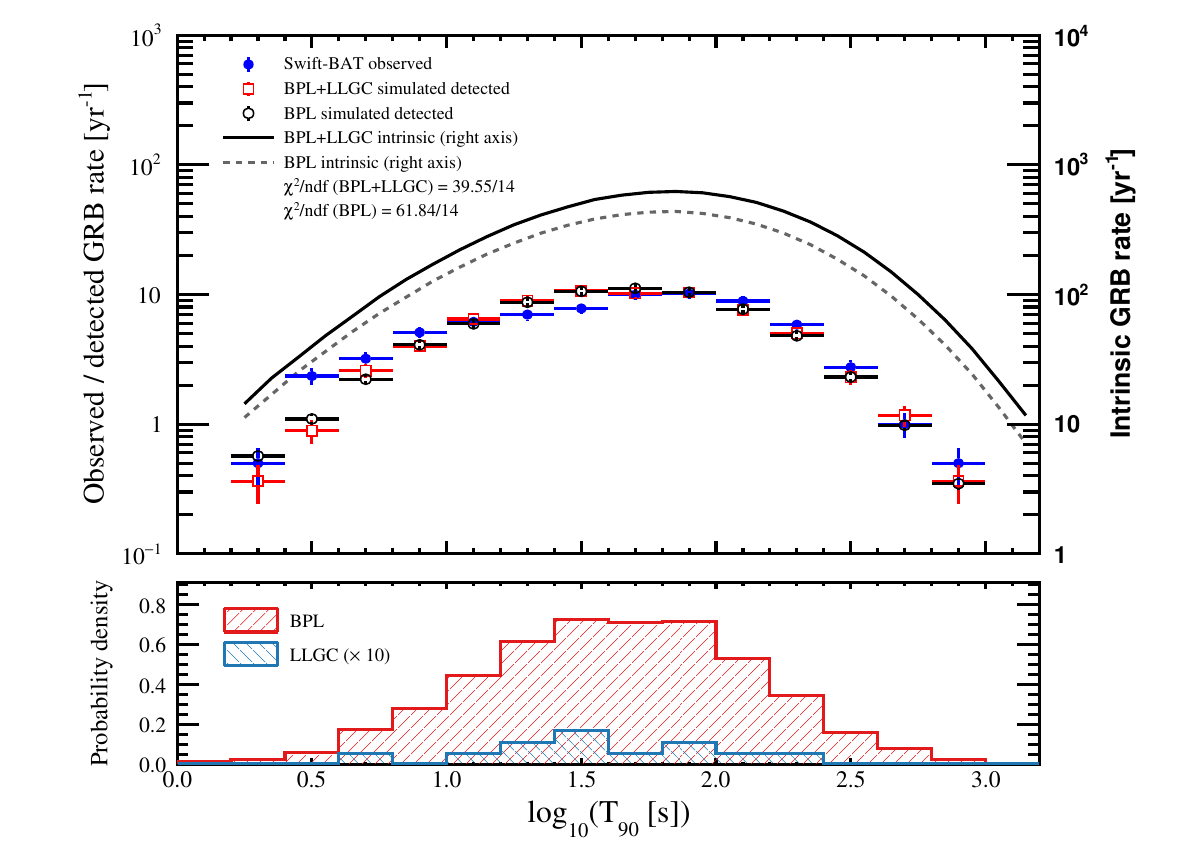}
    \caption{
    Observer-frame duration $T_{90}$ distributions for Fermi-GBM (left) and Swift-BAT (right). Upper panels: Blue points show the observed rates; open red squares and open black circles show simulated detection rates for BPL+LLGC and BPL-only, respectively (left axes). Solid black and dashed gray curves show the corresponding intrinsic rates (right axes). Legends report $\chi^2/\mathrm{ndf}$. Lower panels: Contributions of the BPL (red) and LLGC (blue, multiplied by 10) to the probability density of the detected BPL+LLGC sample.
    }
    \label{fig:t90}
  \end{figure*}

  Figure~\ref{fig:alpha} compares the simulated and observed distributions of fitted photon indices and their relative uncertainties. Both models broadly reproduce the photon-index distributions. In the Fermi-GBM catalog, bursts with $0\leq\alpha_{\rm CPL}<0.5$ typically have larger absolute uncertainties in the fitted index than those near the peak of the observed distribution, which may partly explain why the observed rates exceed the simulated rates in this range. The indices recovered from the Fermi-GBM CPL fits remain close to the input low-energy indices, whereas the Swift-BAT PL indices shift toward more negative values. This difference reflects the quantities measured by the two fits: the CPL index describes the asymptotic low-energy slope, while the PL index measures an effective slope across the 15--150~keV BAT fitting band. Adding the LLGC lowers the reported $\chi^2/\mathrm{ndf}$ for both instruments, and the simulations capture the approximate scale of the relative uncertainties.

  The simulated and observed observer-frame spectral peak-energy distributions for Fermi-GBM have similar peak positions and overall shapes (Figure~\ref{fig:epk}). This comparison is restricted to GBM because the PL model adopted for BAT has no peak-energy parameter. Compared with the intrinsic population, the simulated GBM detections contain a smaller fraction of bursts with low $E_{\mathrm{pk}}^{\mathrm{obs}}$. This deficit is consistent with the adopted relation between source-frame peak energy and peak luminosity, together with the lower detection efficiency for less luminous bursts. The distribution of relative uncertainties in $E_{\mathrm{pk}}^{\mathrm{obs}}$ is broader in the simulation than in the observed sample.
  
  Figure~\ref{fig:eiso} compares the simulated and observed distributions of isotropic-equivalent energy $E_{\rm iso}$. Both models broadly reproduce the distributions, with closer agreement for Swift-BAT than for Fermi-GBM. For GBM, the simulations underpredict the observed rates in several high-$E_{\rm iso}$ bins. The LLGC contributes mainly at low $E_{\rm iso}$ and is more prominent in the detected BAT sample. Adding it lowers the reported $\chi^2/\mathrm{ndf}$ from 23.79/17 to 18.53/17 for BAT, but produces only a small change for GBM, from 38.32/17 to 36.56/17. These comparisons are affected by the additional selection associated with redshift measurements, which is present in the observed samples but is not applied to the simulated detections.
  
  Figure~\ref{fig:t90} compares the observer-frame duration distributions. Both models broadly reproduce their peak positions and overall shapes, with closer agreement for Fermi-GBM than for Swift-BAT. Adding the LLGC lowers the reported $\chi^2/\mathrm{ndf}$ from 27.24/13 to 18.20/13 for GBM and from 61.84/14 to 39.55/14 for BAT, although residual discrepancies remain. The detected LLGC durations overlap substantially with those of the BPL component rather than forming a separate peak. In the simulation, $T_{90}^{\rm obs}$ is derived from $E_{\rm iso}$ and the time-averaged luminosity, so the energy and duration distributions test related predictions of the population model.

\subsection{Fluence and Peak Photon Flux}

  \begin{figure*}[!htp]
    \centering
    \includegraphics[width=0.49\textwidth,trim=6mm 0mm 6mm 0mm,clip]{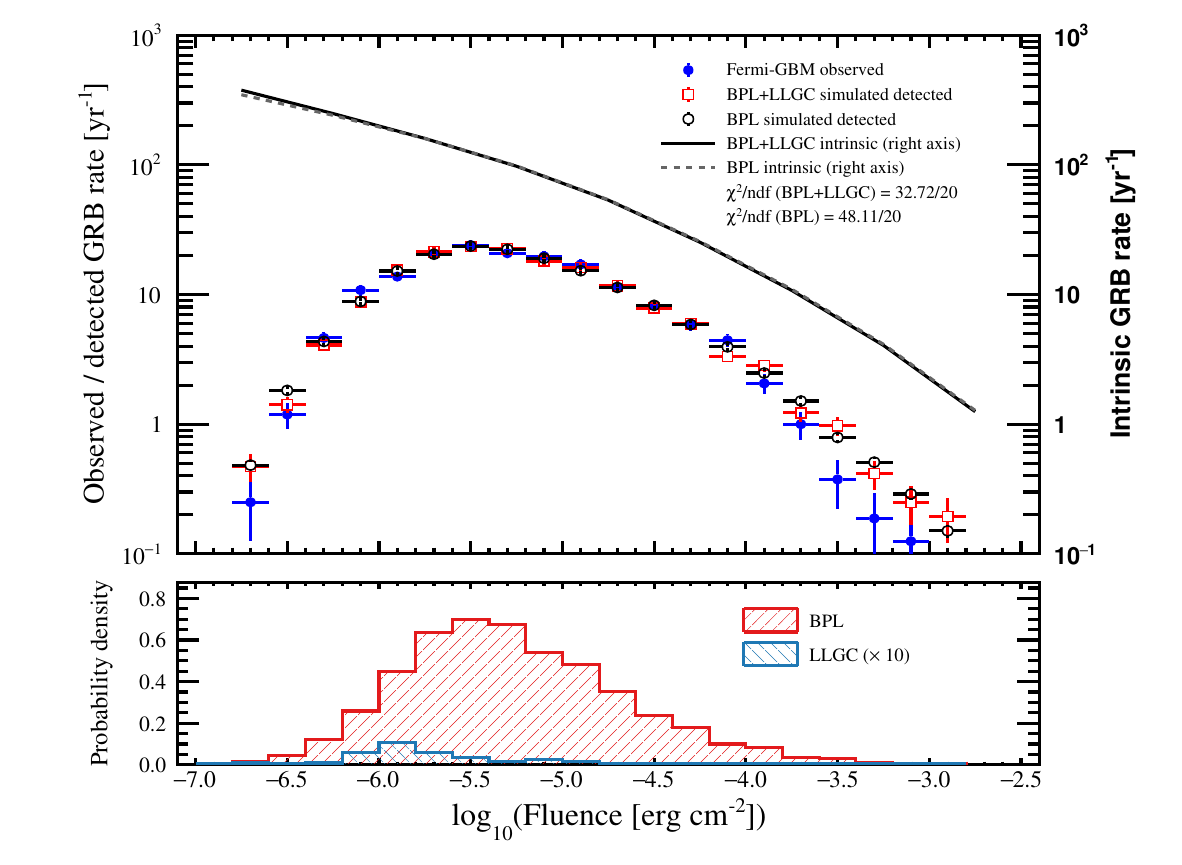}
    \hfill
    \includegraphics[width=0.49\textwidth,trim=6mm 0mm 6mm 0mm,clip]{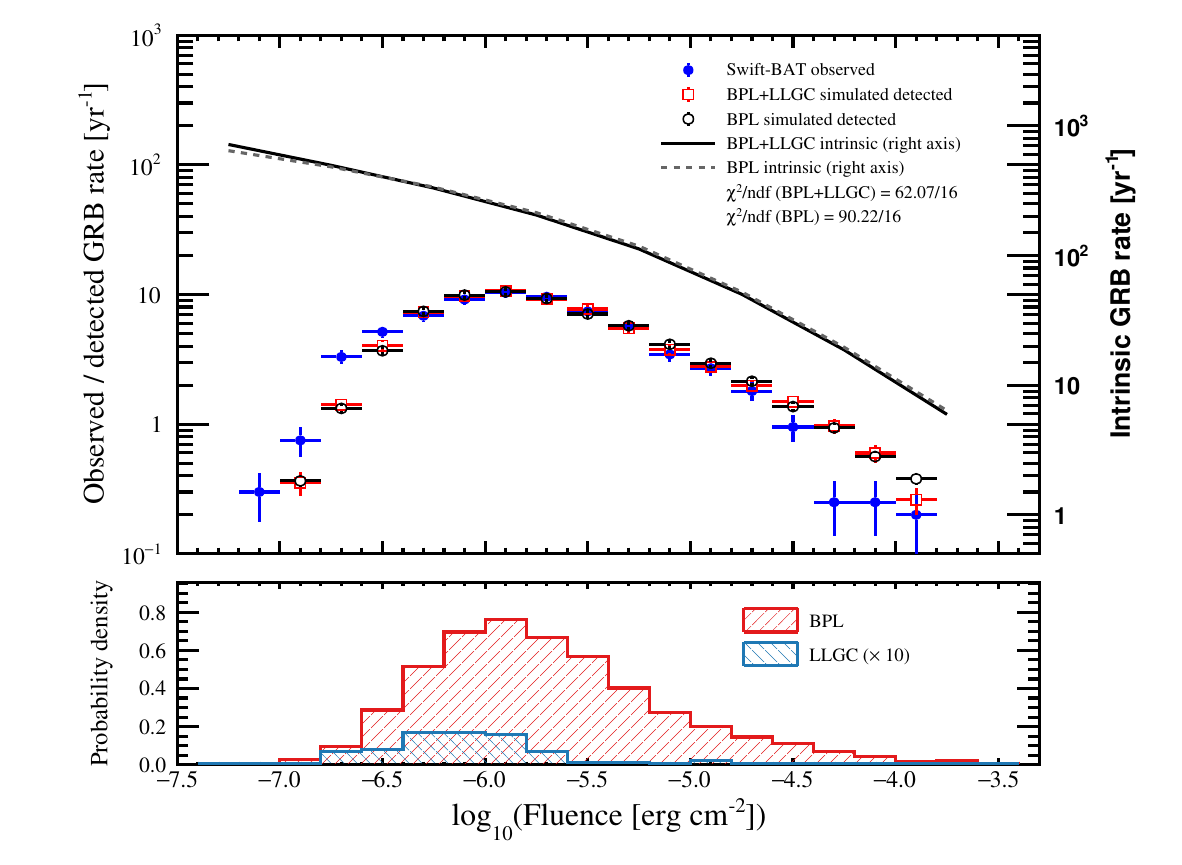}
    \caption{
    Fluence distributions for Fermi-GBM (left) and Swift-BAT (right), measured in the 10--1000~keV and 15--150~keV bands, respectively. Upper panels: Blue points show observed rates; open red squares and open black circles show simulated detection rates for BPL+LLGC and BPL-only, respectively (left axes). Solid black and dashed gray curves show the corresponding rates before trigger selection (right axes). Legends report $\chi^2/\mathrm{ndf}$. Lower panels: Contributions of the BPL (red) and LLGC (blue, multiplied by 10) to the probability density of the detected BPL+LLGC sample.   
    }
    \label{fig:fluence}
  \end{figure*}
  
  Figure~\ref{fig:fluence} compares the simulated and observed fluence distributions for Fermi-GBM and Swift-BAT. Both models broadly reproduce the observed shapes, with closer agreement for GBM. Adding the LLGC lowers the reported $\chi^2/\mathrm{ndf}$ from 48.11/20 to 32.72/20 for GBM and from 90.22/16 to 62.07/16 for BAT. The LLGC contributes mainly at lower fluences and is more prominent in the detected BAT sample. For both instruments, the detected distributions turn over at low fluence, whereas the distributions before trigger selection continue to rise. This difference reflects the preferential loss of weak bursts during trigger selection.

\begin{figure}[htp]
    \centering
    \includegraphics[width=0.49\textwidth,trim=6mm 0mm 6mm 0mm,clip]{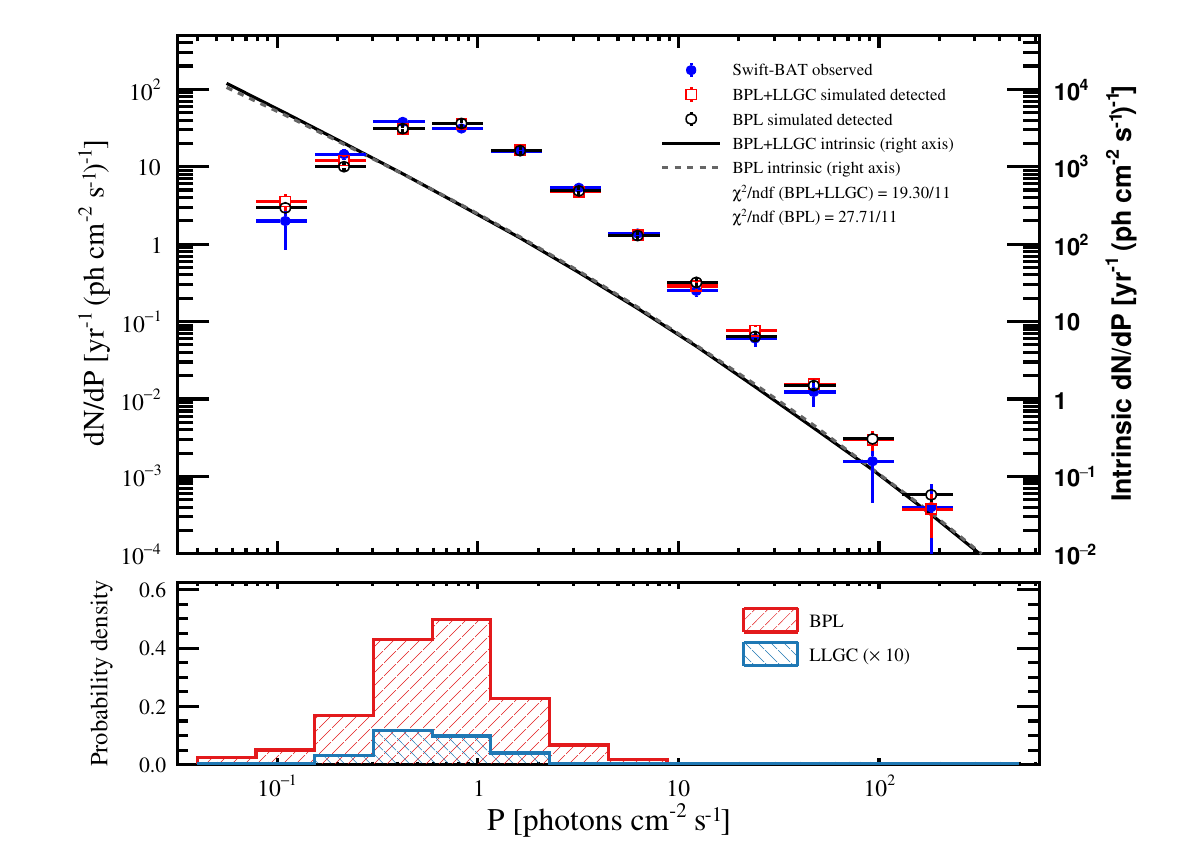}
    \caption{
    Swift-BAT 1~s peak photon flux distribution in the 15--150~keV band. Upper panel: Blue points show the observed differential rate; open red squares and open black circles show simulated detection rates for BPL+LLGC and BPL-only, respectively (left axis). Solid black and dashed gray curves show the corresponding differential rates before trigger selection (right axis). The legend reports $\chi^2/\mathrm{ndf}$. Lower panel: Contributions of the BPL (red) and LLGC (blue, multiplied by 10 for visibility) to the probability density of the detected BPL+LLGC sample.
    }
    \label{fig:peakflux}
  \end{figure}

  Figure~\ref{fig:peakflux} shows the Swift-BAT 1~s peak photon flux $P$, measured over the brightest 1~s interval in the 15--150~keV band. Both models reproduce the location of the observed peak and the decline toward higher fluxes. Adding the LLGC lowers the reported $\chi^2/\mathrm{ndf}$ from 27.71/11 to 19.30/11. The detected LLGC and BPL contributions overlap substantially in peak photon flux. At low fluxes, the observed and simulated detection rates turn over, while the simulated differential rate before trigger selection continues to rise, illustrating the decreasing trigger efficiency for weak bursts. 

\subsection{Contribution to the EGB}

\begin{figure*}[!htp]
    \centering
    \includegraphics[width=0.90\textwidth,trim=6mm 0mm 6mm 0mm,clip]{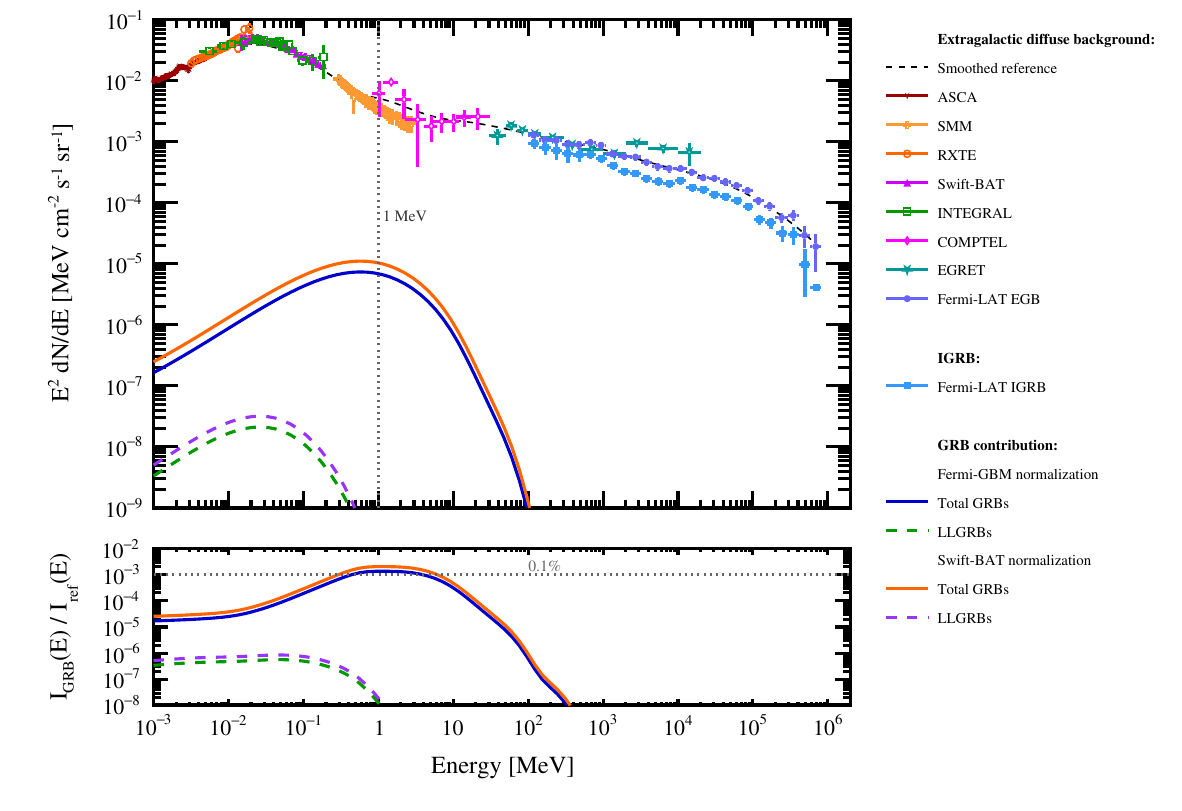}
    \caption{
    Predicted GRB contribution to the EGB.
    In both panels, the solid curves show the contribution from the full BPL+LLGC population (Total GRBs), and the dashed curves show the contribution from bursts drawn from the LLGC (LLGRBs). For the Fermi-GBM event-rate normalization, the Total GRBs and LLGRBs curves are blue and green, respectively. For the Swift-BAT normalization, they are orange and purple, respectively.
    \textit{Upper panel.} The curves show the predicted GRB spectra. The colored data points show measurements of the diffuse background from ASCA \citep{Gendreau1995}, SMM \citep{Watanabe1997}, RXTE \citep{Revnivtsev2003}, Swift-BAT \citep{Ajello2008}, INTEGRAL \citep{Churazov2007}, COMPTEL \citep{Weidenspointner2000}, and EGRET \citep{Strong2004}. Fermi-LAT measurements are shown for both the EGB and the IGRB \citep{Ackermann2015}. The black dashed curve shows the smoothed reference spectrum. The vertical dotted line marks $1~\mathrm{MeV}$.
    \textit{Lower panel.} Each curve shows the ratio of the corresponding GRB intensity to the reference intensity at the same energy. The horizontal dotted line marks a contribution of $0.1\%$.
    }
    \label{fig:diffuse}
  \end{figure*}

  Figure~\ref{fig:diffuse} shows the predicted diffuse prompt emission from the full intrinsic BPL+LLGC population, including bursts below the detection thresholds. The total spectrum peaks below 1~MeV in $E^2 I_{\rm GRB}(E)$ and declines steeply above the peak. The LLGC spectrum peaks at lower energies and contributes only a small fraction of the total GRB intensity.

  We compare these predictions with a smoothed reference spectrum constructed from selected diffuse background measurements, including SMM and COMPTEL at lower energies and Fermi-LAT EGB measurements above 100~MeV. The reference is obtained using a Gaussian-weighted local linear fit in log--log space with a smoothing width of 0.35~dex in photon energy.
  With the Fermi-GBM rate normalization, the predicted GRB intensity is approximately 0.1\% of the reference background at 1~MeV. Applying the Swift-BAT normalization to the same population raises the predicted intensity by a factor of 1.5 at all energies. The fractional contribution is largest around MeV energies and decreases rapidly at higher energies, reflecting the adopted CPL prompt-emission spectrum.

\section{Discussion and Conclusions}

  In this work, we used the GodEyes Monte Carlo framework to investigate how instrumental selection shapes the GRB populations observed by Swift-BAT and Fermi-GBM. We generated a common intrinsic population and simulated its detection and spectral fitting by both instruments. The resulting samples broadly reproduce the main features of the observed distributions of peak luminosity, redshift, spectral properties, duration, and fluence, although discrepancies remain in some quantities. The comparison illustrates how differences in energy coverage, trigger selection, and spectral fitting contribute to the different distributions measured by the two instruments.

  The fitted photon indices provide an example of the effect of instrumental energy coverage and spectral modeling. The PL index obtained over the BAT band describes an effective slope across 15--150~keV, whereas the low-energy index of the CPL model fitted to GBM data describes the asymptotic slope of the spectrum. Their observed distributions therefore probe different aspects of the prompt emission. Trigger selection also affects the relative representation of bursts with different luminosities and spectral peak energies. In our adopted population model, the low-luminosity component contributes mainly to the nearby, low-peak-luminosity end of the simulated BAT sample and is less prominent in the simulated GBM sample. 
  Adding the LLGC improves the reported agreement for several spectral, duration, fluence, and peak-flux distributions, whereas its effects on the luminosity and redshift comparisons are modest and mixed. These improvements do not by themselves establish that a distinct low-luminosity population is required.

  Agreement with observations remains uneven across observables. For the BPL+LLGC model, the Swift-BAT comparison gives $\chi^2/\mathrm{ndf}=19.30/11$ for the 1~s peak photon flux distribution, compared with 62.07/16 for fluence and 39.55/14 for duration. The remaining discrepancies in fluence and duration indicate limitations of the adopted prescriptions.
  These quantities probe different aspects of the emission: the peak photon flux characterizes the brightest interval, while the fluence depends on the emission integrated over the burst. In our simulation, $T_{90}$ is derived from $E_{\rm iso}$ and the average luminosity, and the BAT trigger is approximated by a single significance criterion. The resulting duration and fluence distributions may therefore be sensitive to the adopted temporal and trigger models. A comparison of fluence and duration in bins of peak flux, together with simulations of time-dependent light curves, would help assess the origin of the remaining differences.

  The comparison of redshift, $L_p$, and $E_{\rm iso}$ also depends on selection effects beyond the gamma-ray trigger. 
  These observed distributions are constructed from bursts with measured redshifts,
  whose availability depends on localization and follow-up observations. Optical and near-infrared afterglow brightness, dust extinction, observing depth, and follow-up delay can all affect the probability of obtaining a redshift \citep{2013MNRAS.432.2141C}. Future simulations can connect the prompt GRB population to afterglow emission and model its detectability under representative follow-up conditions. Host galaxy observations can provide an additional route to redshift measurements. Applying these selection steps to the simulated detections would enable a more direct comparison with the observed redshift samples.

  Finally, we estimated the diffuse prompt emission from the full intrinsic BPL+LLGC population, including bursts below the detection thresholds. Under the adopted CPL spectral model, the predicted intensity is approximately 0.1\% of the reference diffuse background at 1~MeV with the Fermi-GBM rate normalization. The Swift-BAT normalization increases this prediction by a factor of 1.5, while the LLGC contributes only a small fraction of the total intensity. The steep decline at higher energies reflects the adopted spectral cutoff; the calculation does not constrain additional high-energy emission components. Future work incorporating population uncertainties, more detailed temporal and trigger models, and redshift-measurement selection would strengthen the interpretation of the observed samples and the resulting diffuse-emission prediction.
  
  \begin{acknowledgments} 
    This work is supported by the National Natural Science Foundation of China (Nos. 12405128, 12333006, and 12275279) and the Science and Technology Projects of Xizang Autonomous Region (grant No. 00061422).
  \end{acknowledgments}

\appendix
\restartappendixnumbering
\twocolumngrid

\section{Observed GRB Parameter Distributions}

  In this appendix, we compare the observed parameter distributions of the Fermi-GBM and Swift-BAT GRB samples, highlighting the differences that motivate instrument-specific simulations.
  The distributions are presented as probability densities for direct comparison.

  \begin{figure*}[t]
    \centering
    \includegraphics[width=0.49\textwidth,trim=6mm 0mm 6mm 0mm,clip]{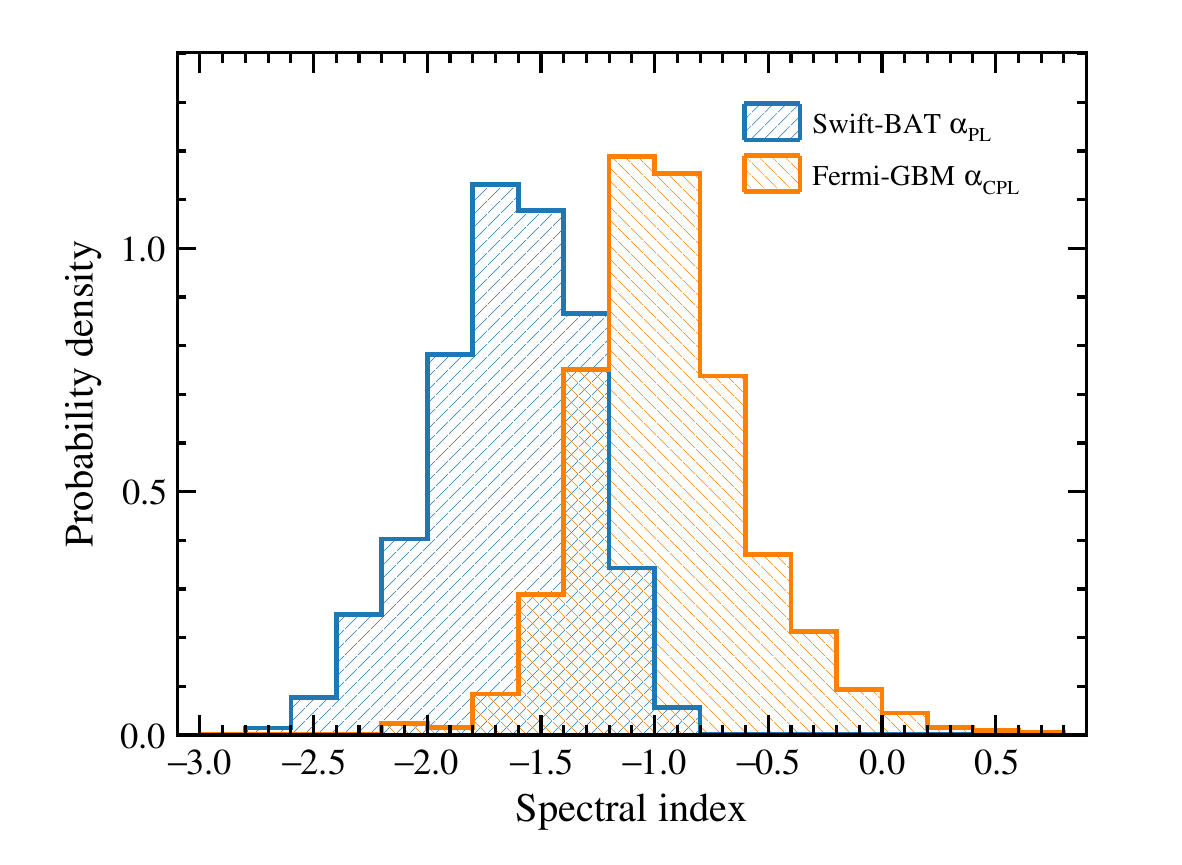}
    \hfill
    \includegraphics[width=0.49\textwidth,trim=6mm 0mm 6mm 0mm,clip]{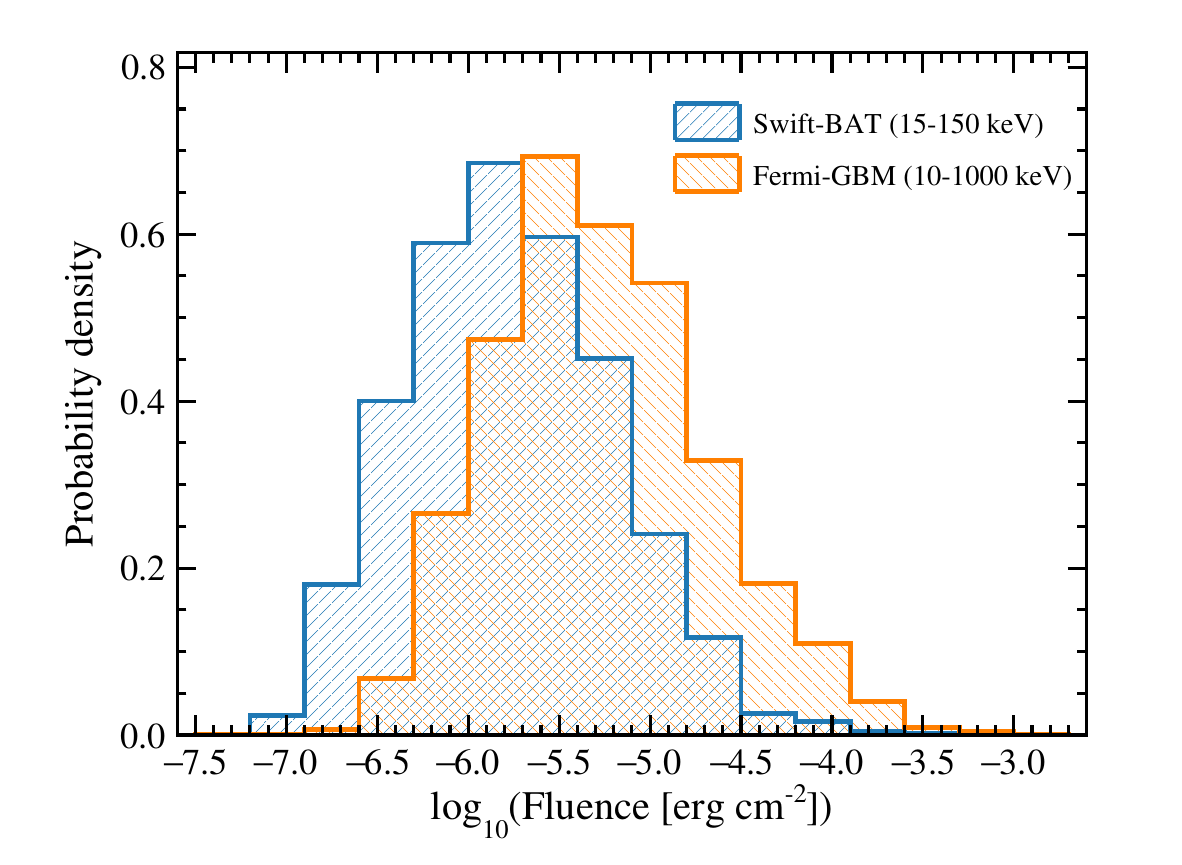}
    \caption{
    Observed distributions of the fitted spectral indices (left panel) and fluence (right panel) for Swift-BAT (blue) and Fermi-GBM (orange). The spectral indices are obtained from PL fits for Swift-BAT and CPL fits for Fermi-GBM, while the fluences are measured in the 15--150 keV and 10--1000 keV bands, respectively.
    }
    \label{fig:exp_alpha_flu}
  \end{figure*}

  Figure~\ref{fig:exp_alpha_flu} shows that the Swift-BAT sample has a spectral index distribution shifted toward more negative values and a fluence distribution peaking at lower values than those of Fermi-GBM.
  However, these differences do not necessarily indicate distinct intrinsic GRB populations, as the two instruments differ in their spectral fitting models, energy coverage, and observational selection effects.

  \begin{figure*}[t]
    \centering
    \includegraphics[width=0.49\textwidth,trim=6mm 0mm 6mm 0mm,clip]{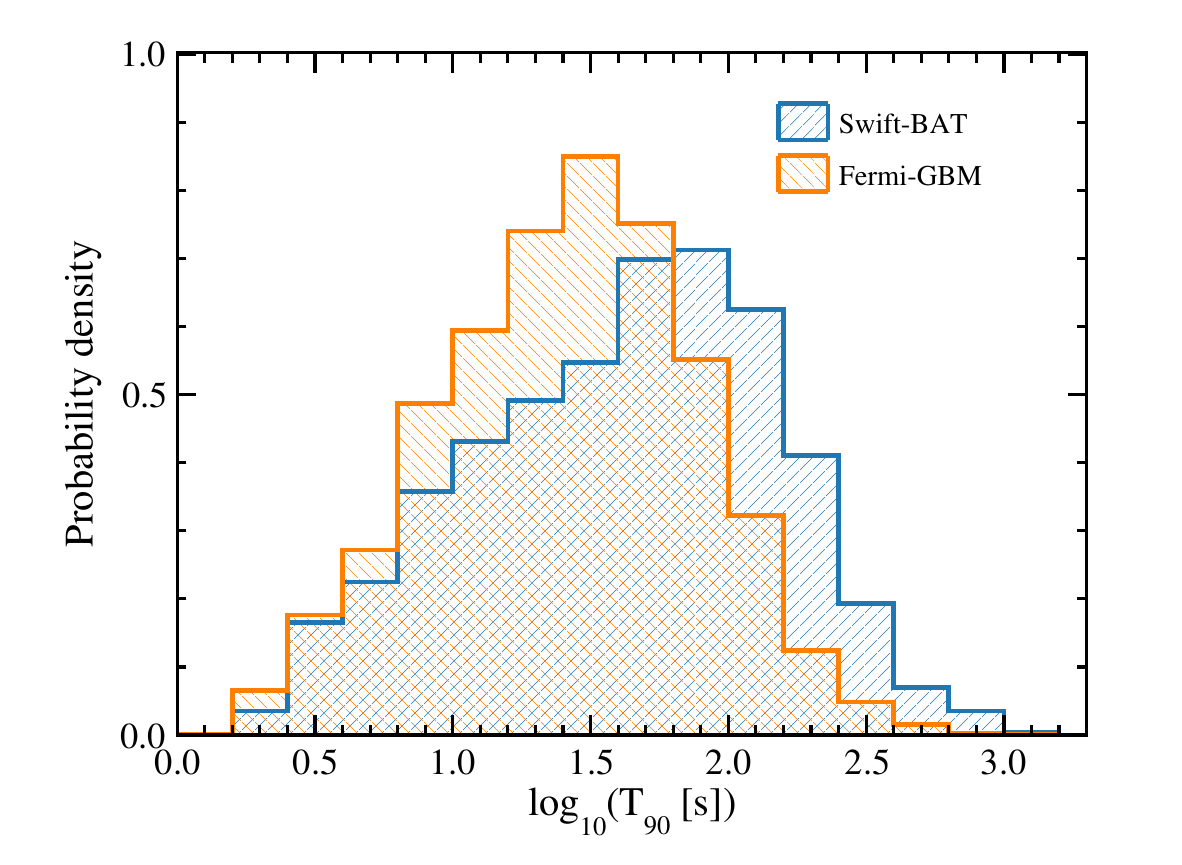}
    \hfill
    \includegraphics[width=0.49\textwidth,trim=6mm 0mm 6mm 0mm,clip]{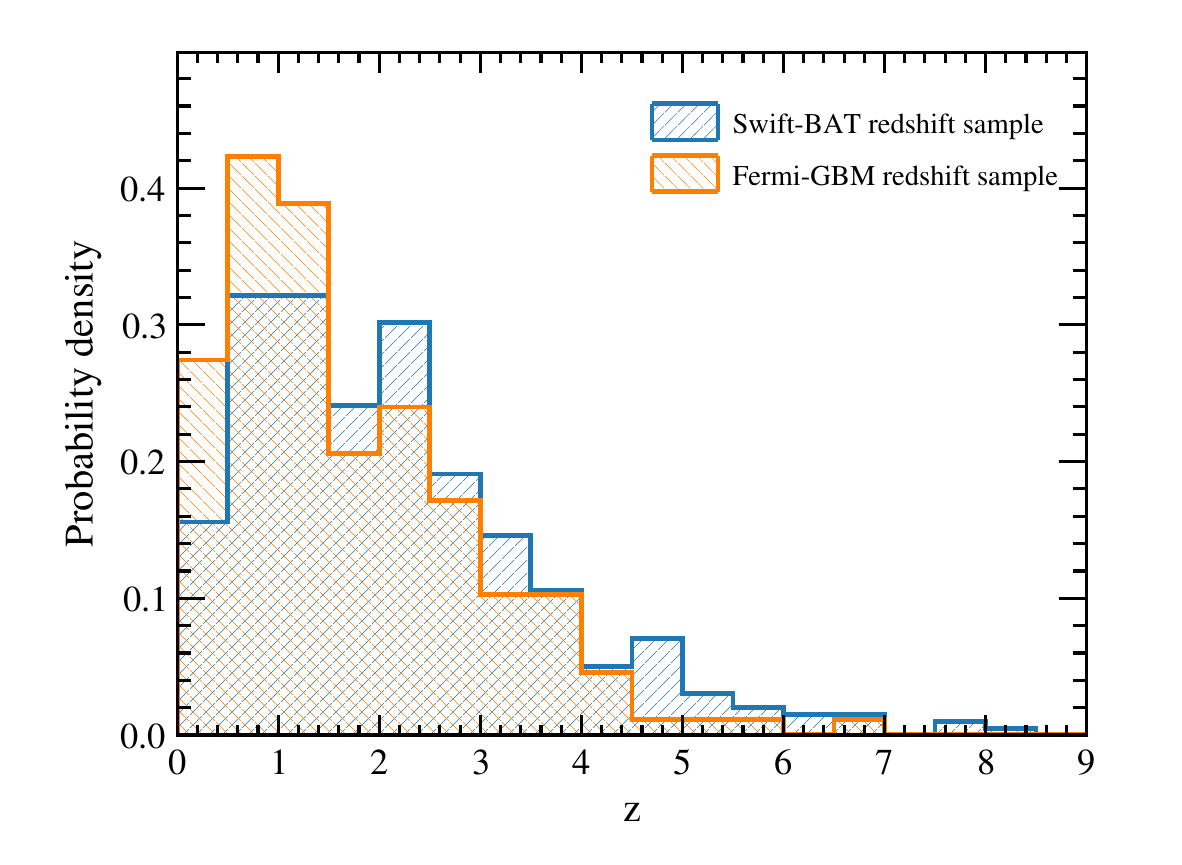}
    \caption{
    Observed distributions of burst duration $T_{90}$ (left panel) and redshift $z$ (right panel) for Swift-BAT (blue) and Fermi-GBM (orange). The burst durations are shown as $\log_{10}(T_{90}/\mathrm{s})$, while the redshift distributions include only GRBs with measured redshifts.
    }
    \label{fig:exp_t90_z}
  \end{figure*}

  Figure~\ref{fig:exp_t90_z} shows that the Swift-BAT sample tends toward longer burst durations than the Fermi-GBM sample.
  The Fermi-GBM redshift sample is more concentrated at lower redshifts, whereas the Swift-BAT sample has a more extended high-redshift tail.
  These differences may be influenced by instrumental selection effects, while the redshift distributions are additionally affected by selection biases associated with follow-up observations and redshift measurements.

  \begin{figure*}[t]
    \centering
    \includegraphics[width=0.49\textwidth,trim=6mm 0mm 6mm 0mm,clip]{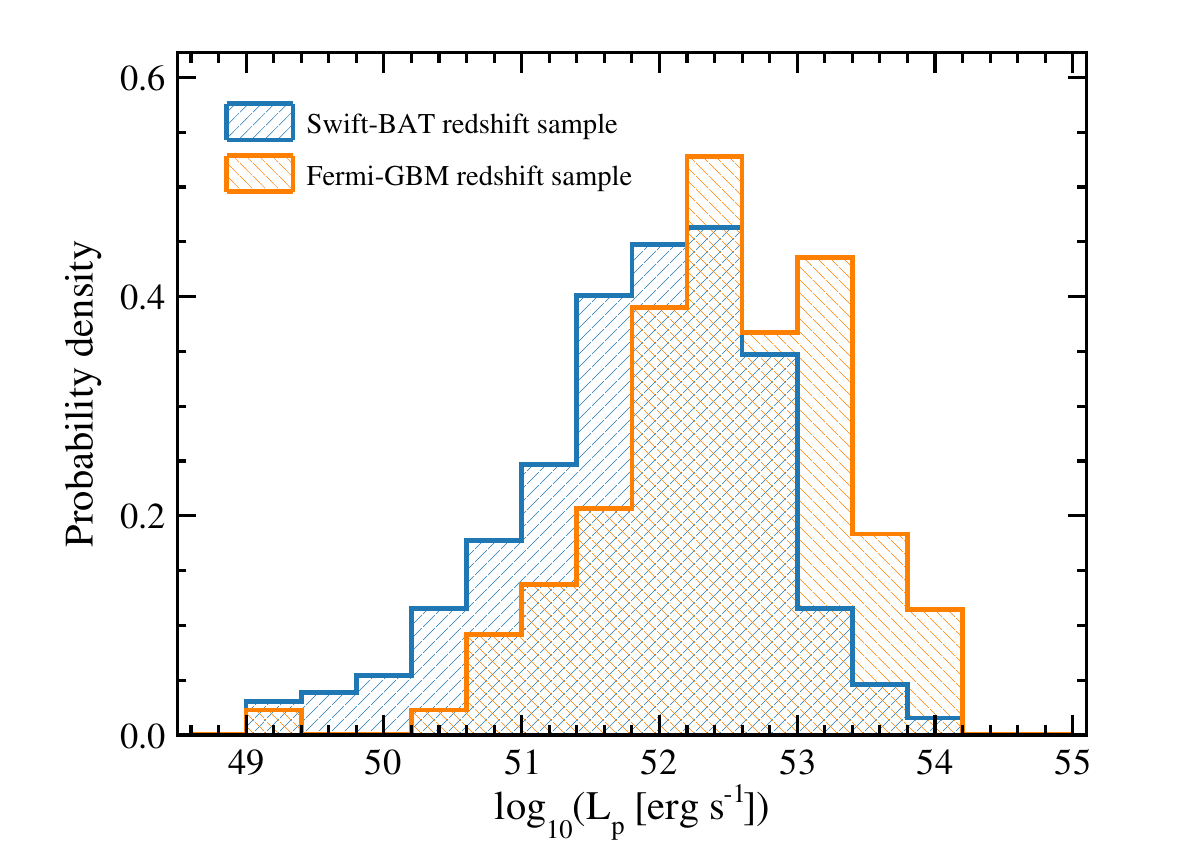}
    \hfill
    \includegraphics[width=0.49\textwidth,trim=6mm 0mm 6mm 0mm,clip]{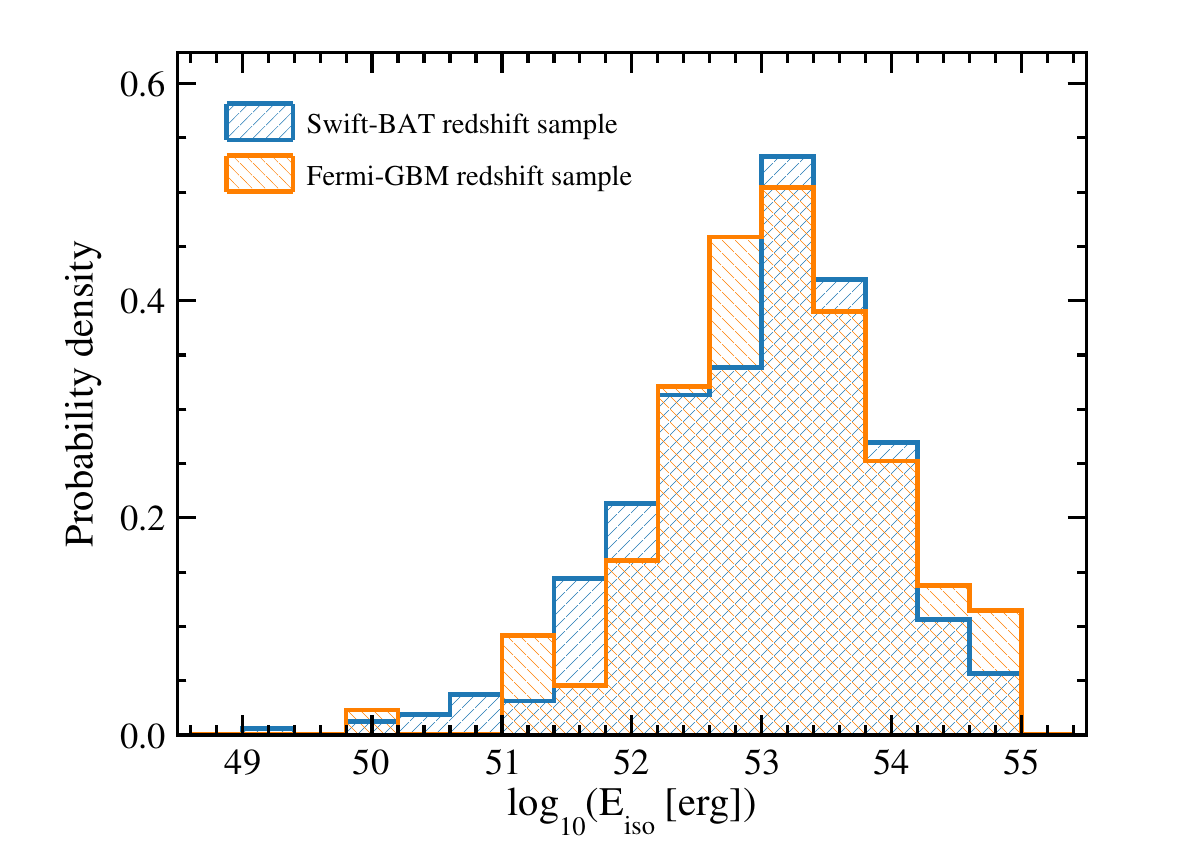} 
    \caption{
    Observed distributions of isotropic-equivalent peak luminosity $L_{\mathrm p}$ (left panel) and isotropic-equivalent energy $E_{\mathrm{iso}}$ (right panel) for GRBs with measured redshifts in the Swift-BAT (blue) and Fermi-GBM (orange) samples.
    }
    \label{fig:exp_lp_eiso}
  \end{figure*}

  Figure~\ref{fig:exp_lp_eiso} shows that the Swift-BAT sample has a greater relative proportion of GRBs at lower peak luminosities, whereas the Fermi-GBM distribution is shifted toward higher $L_{\mathrm p}$ values.
  In contrast, the $E_{\mathrm{iso}}$ distributions exhibit substantial overlap and broadly similar shapes.
  These observations motivate further investigation of a possible additional low-luminosity GRB component, while accounting for instrumental selection effects and biases associated with redshift measurements.

  \bibliography{ref}{}
  \bibliographystyle{aasjournalv7}

  \end{document}